# Combined effect of mechanical activation and hydrothermal treatment on forsteritic olivine

Jordan Mravca-Bailey[a,b], Claire E. White[a,b*]

[a] Department of Civil and Environmental Engineering, Princeton University, USA

[b] Andlinger Center for Energy and the Environment, Princeton University, USA

[*]Corresponding author.

## Abstract

Dissolution kinetics of forsteritic olivine have been widely studied due to the potential use of this material as a feedstock for permanent storage of $CO_2$ via carbon mineralization. In this investigation the combined effect of mechanical activation via ball milling and low-temperature partially saturated hydrothermal treatment (100 °C, 24 hours) on the dissolution behavior of forsteritic olivine has been elucidated. The physical, microstructural, and phase changes caused by ball milling for up to 32 hours have been characterized using X-ray diffraction (XRD), Fourier-transform infrared spectroscopy (FTIR), thermogravimetric analysis (TGA), and laser diffraction. XRD and FTIR data revealed that extended milling largely amorphized enstatite and the hydrous silicate impurity phases (lizardite, clinochlore, talc, phlogopite, tremolite) present in this natural olivine sample (~87 wt% forsterite) without significantly altering the forsterite crystal structure. When the 32 hours milled olivine was subjected to hydrothermal treatment, TGA data showed a nearly 3x increase in total weight loss (~0.81 to ~2.16 wt%) from 110-900 °C, indicating a significant increase in chemically bound water, suggesting the formation of a new hydrous phase. Synchrotron X-ray diffraction and small-angle X-ray scattering confirmed the emergence of magnesium silicate hydrate (M-S-H) gel, formed from the amorphized impurity phases. Far-from-equilibrium dissolution experiments in pH 2 sulfuric acid showed that while 32 hours of milling greatly increased the dissolution rate of olivine due to amorphization of the impurity phases, the formation of M-S-H acted as a passivating layer, hindering $Mg^{2+}$ release. These findings demonstrate the importance of understanding how the impurity phases present in natural olivine are altered during processing for carbon mineralization and other industrial applications.

# 1. Introduction

Atmospheric $CO_2$ concentrations have risen to levels unprecedented in human history, and the Paris Agreement established the global target of limiting warming to 1.5-2 °C above pre-industrial levels. This goal requires both rapid decarbonization and large-scale $CO_2$ removal from the atmosphere [1–3]. One of the most promising $CO_2$ removal strategies is carbon mineralization, which leverages the natural geochemical reaction between calcium- or magnesium-containing silicate minerals and $CO_2$ to permanently sequester carbon in stable carbonate phases [4–7]. Forsteritic olivine, the Mg-rich end member of the olivine solid solution series $(Mg,Fe)_2SiO_4$, is one of the most abundant minerals in the Earth’s upper mantle and is considered an attractive feedstock for carbon mineralization due to its high magnesium content and widespread availability [8–10]. The overall dissolution reaction of forsteritic olivine in acid follows Rx. 1, where the released $Mg^{2+}$ ions are subsequently available to react with dissolved $CO_2$ to form stable carbonate minerals that can permanently sequester $CO_2$ [9,11].

$$Mg_2SiO_4 \text{ (s)} + 4H^+ \text{ (aq)} \rightarrow 2Mg^{2+} \text{ (aq)} + H_4SiO_4 \text{ (aq)} \qquad \text{(Rx. 1)}$$

Due to its promise as a magnesium source for carbon mineralization, the dissolution kinetics of olivine have been widely characterized under a variety of conditions [12]. Among this research are various methods to further increase the reactivity of olivine. Mechanical activation (i.e., high-energy grinding/milling) has been widely studied as a pretreatment method to increase the reactivity of olivine for carbon mineralization purposes [12] since it increases the specific surface area and therefore number of accessible reaction sites. Moreover, this form of activation can introduce structural disorder and amorphization at sufficiently high milling energy [13,14]. Work by Haug et al. demonstrated that mechanical activation of olivine with a planetary ball mill for 60 minutes at 500 rpm increased the dissolution rate of olivine by three orders of magnitude compared to the unactivated sample [15]. Additionally, Kleiv and Thornhill showed that, in a planetary ball mill at 500 rpm, 25 minutes of dry milling followed by 5 minutes of wet (with distilled water) milling increased the specific surface area of the material to ~64 $m^2/g$, compared with ~4 $m^2/g$ obtained from 30 minutes of dry milling [13] and 0.47 $m^2/g$ for the same olivine sand before milling [15]. Atashin et al. found that ball milling for 30 minutes at 200 rpm increased the specific surface area to ~9 $m^2/g$ compared to ~1 $m^2/g$ for the unactivated sample [16].

The Albany Research Center also investigated ultrafine grinding of olivine to enhance carbonation reactivity and found that 60 minutes of wet grinding in an attrition mill reduced the median particle size to less than 4 µm (from ~19 µm) and increased the specific surface area to 14.2 $m^2/g$ (from 4.6 $m^2/g$) [17]. During a one-step carbonation treatment, this increased the carbonation conversion from 5.1% to 81.3% [17]. Similarly, Rigopoulos et al. reported a 295% enhancement in olivine carbonation conversion after 4 hours of milling in a planetary mono mill with ethanol [18]. Interestingly, much of the olivine dissolution literature to date uses phase pure olivine of nearly identical chemical composition from the same geologic formation in San Carlos, Arizona [12,19]. However, natural forsteritic olivine is rarely a pure phase - it typically contains impurity phases such as serpentine group minerals (lizardite, antigorite, chrysotile), chlorite, talc, tremolite, and phlogopite [20]. While the effect of mechanical activation on olivine surface area and bulk reactivity has been studied, its impact on the impurity phases present in natural olivine and the consequences of those phase changes on properties such as reactivity remain poorly characterized.

Although olivine has relatively favorable dissolution kinetics, passivating secondary phases can form on particle surfaces during the dissolution and carbonation process, hindering the conversion progress. Work by Daval et al. found that during dissolution of San Carlos olivine in water at 90 °C and $pCO_2$ of 20-25 MPa, $Mg^{2+}$ is preferentially leached from forsterite, leaving behind a Si-rich amorphous residue at the particle surface [21]. This silica passivating layer reduced long-term olivine dissolution rates by 2 to 5 orders of magnitude relative to far from equilibrium rates, making long-term carbonation significantly less efficient than short term experiments would predict [21]. Pokrovsky and Schott also found that at pH <9 and 25 °C, a thin (<20 Å) Mg-depleted, Si-rich layer forms on the surface of San Carlos olivine through $Mg^{2+} \leftrightarrow 2H^+$ exchange, followed by polymerization of the protonated $SiO_4$ tetrahedra [22]. Sissmann et al. observed the formation of a Si-rich layer on the surface of dissolving San Carlos olivine grains at $pCO_2$ of 280 bar and T = 120 °C in water, however, under the same experimental conditions at T = 170 °C, an Fe-bearing serpentine-like phase formed [23]. In both cases, the rate of olivine carbonation was controlled (and slowed) by the secondary phase [23]. Therefore, understanding the structure of passivating phases and under which conditions they form is critical for the practical deployment of olivine-based carbon mineralization.

Despite substantial research focused on olivine dissolution rates under a variety of conditions, including after mechanical activation using a range of mill types and milling conditions (i.e., planetary and attrition mills, dry and wet milling), it has yet to be reported how milling and hydrothermal treatment alter the impurity phases in natural olivine (conditions that may be present during wet milling operations), and how these alterations may in turn affect measured olivine reactivity. This paper addresses the gap by investigating the effect of mechanical activation via ball milling and low-temperature partially saturated hydrothermal treatment (100 °C, 24 hours) on forsteritic olivine containing the impurity phases clinochlore, talc, phlogopite, enstatite, tremolite, and lizardite. Olivine has been milled for up to 32 hours and the resulting physical, microstructural, and mineralogical changes were characterized using X-ray diffraction (XRD), Fourier-transform infrared spectroscopy (FTIR), thermogravimetric analysis (TGA), and laser diffraction. The 32 hour milled sample has then been subjected to heat treatment (i.e., dry) or hydrothermal treatment (i.e., wet), followed by characterization using gas sorption with the Brunauer–Emmett–Teller (BET) method, synchrotron X-ray diffraction (SXRD), small-angle X-ray scattering (SAXS), and scanning electron microscopy-energy dispersive X-ray spectroscopy (SEM-EDS). Finally, far-from-equilibrium dissolution experiments in pH 2 sulfuric acid solution were conducted to quantify the effect of milling and hydrothermal treatment on the rate of $Mg^{2+}$ release.

## 2. Materials and methods

### *2.1 Materials*

Olivine was obtained from AGSCO corporation as olivine sand LE 120. The chemical analysis of the source olivine was provided by the supplier and is presented in Table 1.

**Table 1.** Average composition of AGSCO olivine (provided by supplier).

| **Component** | $MgO$ | $SiO_2$ | $Fe_2O_3$ | $Cr_2O_3$ | $Al_2O_3$ | $NiO$ | $MnO$ |
| --- | --- | --- | --- | --- | --- | --- | --- |
| **Average (wt %)** | 49.8 | 41.6 | 7.4 | 0.45 | 0.37 | 0.32 | 0.09 |

### *2.2 Mechanical activation*

Olivine was mechanically activated using a Retsch planetary ball mill PM100. 160 g of olivine was placed in a 250 mL zirconium oxide milling jar with 50 × Ø10 mm zirconium oxide balls and milled at 300 rpm for 2, 8, 16, and 32 hours. For all samples milled for more than 2 hours, milling was paused for 30 minutes every hour to prevent excessive heating of the material. The milled olivine samples are denoted as 2 hours, 8 hours, 16 hours, and 32 hours. The as received olivine sample is denoted as 0 hours.

### *2.3 Hydrothermal treatment*

Partially saturated hydrothermal treatment was performed by combining 10 g of 32 hours olivine with 10 mL deionized water in a borosilicate glass container and heating in a furnace at 100 °C for 24 hours (denoted as 32 hours heated wet). The container lid remained ajar throughout to allow water to slowly evaporate during heating. Additionally, a control dry sample was created using the same heating conditions but without the water (denoted as 32 hours heated dry).

### *2.4 Dissolution experiments*

Dissolution experiments were performed to measure the rate of $Mg^{2+}$ dissolution from olivine at ambient conditions (T = 21 °C). These experiments were performed on the 0 hours, 32 hours, 32 hours heated dry, and 32 hours heated wet samples of olivine. Here, 1.0 g of sample was placed in 500 mL of pH 2 sulfuric acid solution, prepared by diluting concentrated $H_2SO_4$ (ACS reagent grade, Sigma-Aldrich, product no. 258105) with deionized water, and stirred continuously at 500 rpm. At each time point (0, 0.5, 1.0, 1.5, 2.0, 24.0 hours), 1 mL of solution was taken from the experiment and filtered through a 0.22 μm sterile PVDF syringe filter (Fisher

Scientific) into a Savillex PFA vial. These samples were dried overnight on a hot plate at 100 °C and later rehydrated with 2 vol% $HNO_3$ (70%, purified by redistillation, ≥99.999% trace metals basis, Sigma-Aldrich, product no. 225711) immediately before measurement of Mg and Fe concentrations, monitored as $^{24}Mg$ and $^{57}Fe$, using a quadrupole inductively coupled plasma mass spectrometer (ICP-MS, Thermo Scientific iCAP Q).

## *2.5 Characterization methods*

For XRD, TGA, and FTIR, the as received olivine was too coarse to accurately characterize, so it was ground by hand with an agate mortar and pestle to achieve a median particle size of 34.2 μm (measured by laser diffraction). This sample is denoted as “hand ground.”

Specific surface area (SSA) of the 0 hours, 32 hours, 32 hours heated dry, and 32 hours heated wet samples was measured on a Micromeritics 3Flex using the 3 point BET method with $N_2$ as the adsorptive in the relative pressure ($P/P_0$) range 0.1 to 0.3. Prior to measurement, the olivine powders were degassed under vacuum on a Micromeritics Smart VacPrep at 60 °C for 10 minutes. Sample masses of approximately 1.5 g and 5.0 g were used for the 32 hours and 0 hours milled samples, respectively, to account for the expected lower SSA of the 0 hours sample. The particle size distribution of olivine powders was measured using laser diffraction on a Mastersizer 3000 (Malvern Panalytical) with a Hydro EV accessory. The data are reported as a mean of 10 × 10 sec. repeat measurements in deionized water stirred at 1000 rpm.

XRD patterns of the hand ground and milled (2, 8, 16, and 32 hours) olivine samples were collected on a Bruker D8 Advance X-ray diffractometer in Bragg-Brentano geometry using a Cu X-ray tube operated at 40 kV and 40 mA. Data were collected from 5° to 70° 2θ with a step size of 0.01° 2θ and a dwell time of 1 s per step. The instrument was configured with a 0.2 mm aperture slit, 2.5 degrees° Soller slits, and a nickel filter to suppress Cu Kβ radiation. Samples were loaded into PMMA sample holders by pressing the powder firmly with a glass slide. This loading method introduces some preferred orientation of the crystallites, which enhances the intensity of low-angle Bragg peaks and is advantageous for identifying and analyzing the impurity phases in this investigation. Due to this strong preferred orientation in the laboratory

XRD patterns, quantitative phase analysis has instead been carried out on the SXRD data of the hand ground sample, as outlined in detail below.

TGA was performed on a PerkinElmer Pyris 1 for the hand ground, 32 hours, 32 hours heated dry, and 32 hours heated wet samples. Approximately 20 mg of sample was loaded into a platinum crucible and heated from 20 °C to 900 °C at a heating rate of 10 °C/min in an $N_2$ environment. TGA weight % data are normalized to 100 wt% at 30 °C to exclude stabilization effects associated with the first 10 °C of heating. Due to the relatively minor measured weight loss for these samples, data are presented as the mean of 3 scans with the shaded region as standard deviation. Derivative TGA (DTG) curves show the derivative of the mean TGA for each sample and are smoothed with a rolling average of 50 data points to aid comparison.

FTIR data were collected with a Perkin Elmer Frontier FT-IR Spectrometer with a universal attenuated total reflectance (UATR) attachment, where the instrument was purged with $N_2$ gas for 1 hour prior to measurement to remove atmospheric $CO_2$ and $H_2O$. Each sample (hand ground, 32 hours, 32 hours heated dry, and 32 hours heated wet) is reported as the mean of 4 measurements, where the powder sample was gently stirred between measurements to probe a different sample location. For each measurement, 64 scans were accumulated from 4000-550 $cm^{-1}$ at a scan speed of 4 cm/s and resolution of 4 $cm^{-1}$.

SAXS data were collected on a Xenocs Xeuss 3.0 with a Dectris EIGER2 Si 1M, S/N E-02-0324 detector for the 32 hours and 32 hours heated wet samples. Each powder sample was mounted between two sheets of polyimide film in a 1mm thick holder and measured for 180 s at a sample-to-detector distance of 275 mm. The X-ray wavelength was 1.541889 Å and each sample was measured in the Q range of 0.00055-0.96 $Å^{-1}$. Data reduction, including azimuthal integration and background subtraction of polyimide film, was performed using XSACT v2.7.

SXRD experiments were conducted on the hand ground, 32 hours, 32 hours heated dry, and 32 hours heated wet samples at the 28-1D-1 beamline at the National Synchrotron Light Source II at Brookhaven National Laboratory. Each sample was measured twice for 0.1 seconds at a sample-to-detector distance of 1000 mm using a wavelength of 0.1665 Å. Scattering patterns were collected on a PerkinElmer XRD 1621 digital imaging plate detector, then the two images for each sample were integrated and averaged using Dioptas v0.7.1. A $LaB_6$ sample was also measured to provide calibration parameters. Samples were measured in 1 mm diameter polyimide capillaries and the capillary scattering was subtracted from diffraction patterns after integration. To account for variations in synchrotron beam intensity and sample packing density, the SXRD patterns were normalized to the maximum intensity of the forsterite phase peak at $Q = 2.55$ $Å^{-1}$.

Quantitative phase analysis was performed by Rietveld refinement of the SXRD pattern of the hand ground olivine powder using GSAS-II [24] over the Q range 0.56-10.31 $Å^{-1}$. Starting crystal structures were taken from the Inorganic Crystal Structure Database (ICSD collection codes: forsterite 9685, enstatite 290215, tremolite 82413, phlogopite-2M1 190030, lizardite-2H1 87439, clinochlore 66258, talc 26741) [25]. The refined parameters were phase fraction (all phases), unit cell parameters (forsterite, enstatite, lizardite, clinochlore, tremolite), a second-order spherical harmonics preferred orientation correction (forsterite and enstatite), Mg and Fe site fractions (forsterite and enstatite), and $U_{iso}$ (forsterite). $U_{iso}$ was held at 0.005 $Å^2$ for all atoms in the impurity phases, including enstatite. The background was modeled with a 10 term Chebyshev polynomial with 22 fixed points. The final refinement gave $R_{wp} = 6.64\%$ and all refined parameters are reported in Table S1.

Backscattered electron images were collected on the 32 hours, 32 hours heated dry, and 32 hours heated wet samples on a FEI Verios 460XHR scanning electron microscope with an accelerating voltage of 5, 10, or 15 kV. The samples were imaged at a working distance of ~4 mm with a vacuum level of $< 5 \times 10^{-6}$ Torr. Prior to imaging, a small amount of powder sample was lightly pressed onto carbon tape and coated with ~6 nm of iridium using a Leica EM ACE600 sputter coater. An Oxford energy dispersive X-ray spectrometer (EDS) was used with 3 kV accelerating voltage for elemental analysis of the samples.

## 3. Results and discussion

### *3.1 Effect of milling on particle size*

Figure 1 shows the full particle size distribution curves of the olivine milled for 0, 2, 8, 16, and 32 hours, as measured by laser diffraction. These data show that the olivine powders consist of 3 main size populations: small particles (peak centered around 1 μm), medium sized particles (peak centered around 5-10 μm), and large particles (peak centered >10 μm). The peak of the largest population shifts to a smaller size as milling time increases, but apart from the change from 0 to 2 hours, this peak does not notably decrease in height. The small and medium population peaks remain at approximately the same size location as milling time increases, but peak volumes increase significantly. Median particle size ($d_{50}$), calculated from the particle size distribution, is displayed as a function of milling time in Figure 2. These data demonstrate a decaying exponential reduction in median particle size as a function of milling duration, which is typical mineral comminution behavior [26].

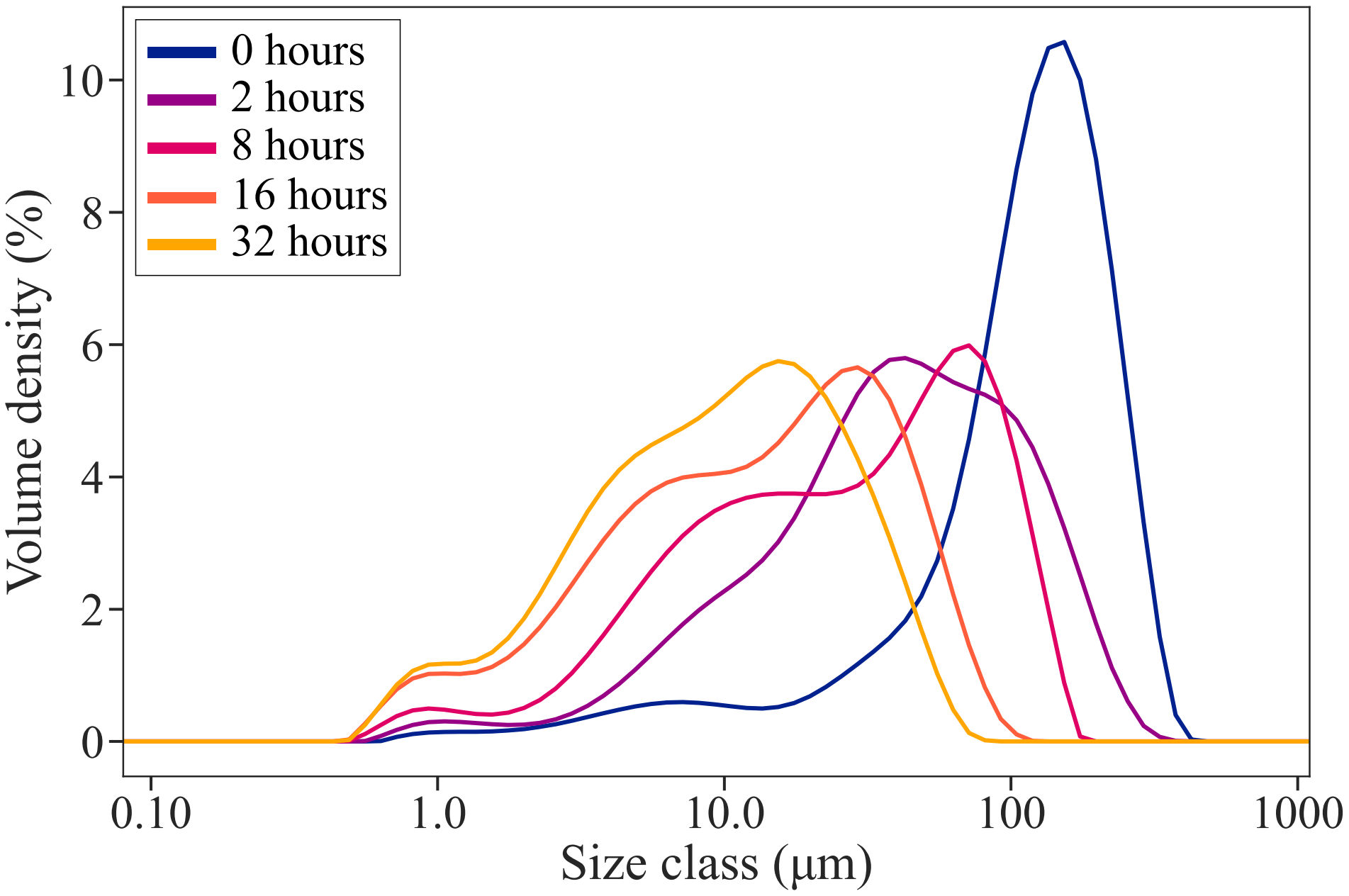

**Figure 1.** Particle size distribution of olivine milled for 0, 2, 8, 16, and 32 hours.

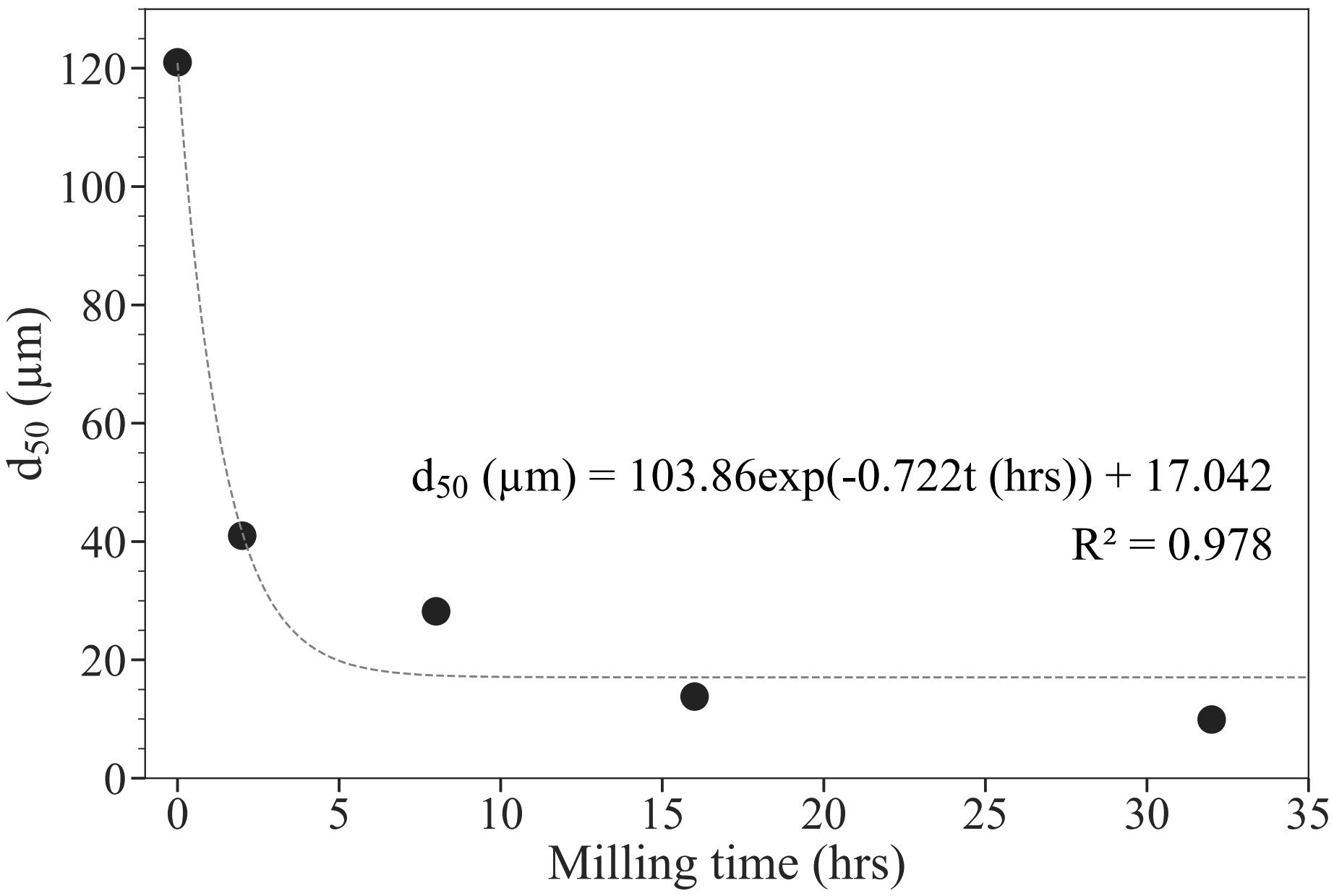

**Figure 2.** Median particle size ($d_{50}$) of olivine as a function of milling time.

### ***3.2 Effect of milling and hydrothermal treatment on crystal structure of forsteritic olivine and its impurity phases***

Figure 3 shows the XRD patterns of hand ground olivine compared to olivine milled for 2, 8, 16, and 32 hours. In the diffraction pattern for hand ground olivine, all forsterite Bragg peaks are labeled and other peaks assigned solely to impurity phases are also identified. Rietveld refinement of the SXRD pattern (Figure S1) shows that the hand ground olivine consists of 87.4 wt% forsterite, 7.2 wt% enstatite, 2.0 wt% tremolite, 0.2 wt% phlogopite-2M1, 0.9 wt% lizardite-2H1, 1.9 wt% clinochlore, and 0.4 wt% talc (Table 2, note that the accuracy of this quantification technique is ~1 wt.% for SXRD data) [27]. Although extensive ball milling significantly reduces the particle size of the olivine powder (as seen in Figure 2), it does not lead to systematic peak broadening or significant reduction in peak intensity of the forsterite phase. However, there is some overall variation in forsterite relative peak intensities due to inadequate particle statistics (i.e., insufficient random orientation of crystallites contributing to each peak) in these samples which is attributed to the presence of a population of large crystallites contained within the large particles (>10 μm) [28].

The excessive force from extensive ball milling to achieve a sufficiently fine particle size can lead to the impurity phases (i.e., everything apart from forsterite) in the olivine becoming nanocrystalline or amorphous [29]. As shown in Figure 4, the impurity phases in the XRD patterns show a marked decrease in Bragg peak intensity with extended milling times, with most impurity phase peaks completely vanishing by 32 hours. Comparison of the rate of peak intensity decrease with the corresponding Mohs hardness of the impurity phase reveals an inverse correlation. For example, Figure 4c shows a gradual decrease in the enstatite (Mohs hardness 5-6) peak centered at $28.2° 2\theta$, with a distinct peak remaining at 32 hours. In contrast, the lizardite-2H1 peak (Mohs hardness 2.5) centered at $28.6° 2\theta$ vanishes completely with 8 hours of milling. While the peaks for all impurity phases are affected by milling, all but enstatite effectively vanish from the XRD pattern by 32 hours of milling. We also find no newly created peaks or clear evidence of diffuse scattering (i.e., amorphous contributions) from extended milling. There are no new Bragg peaks in the XRD pattern indicating contamination from the zirconia ball milling materials [30].

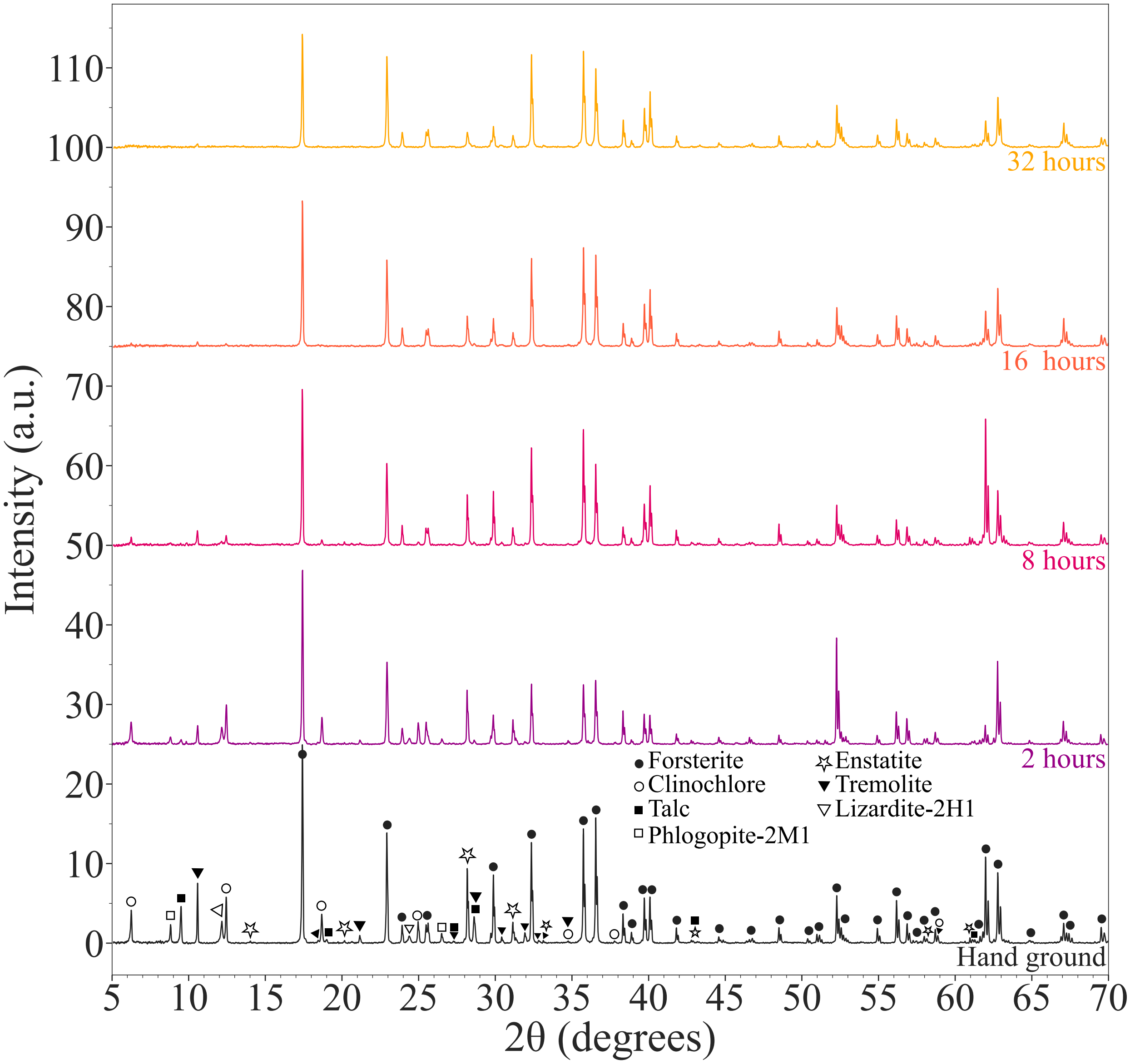

**Figure 3.** Laboratory X-ray diffraction patterns of olivine ground by hand and milled for 2, 8, 16, and 32 hours.

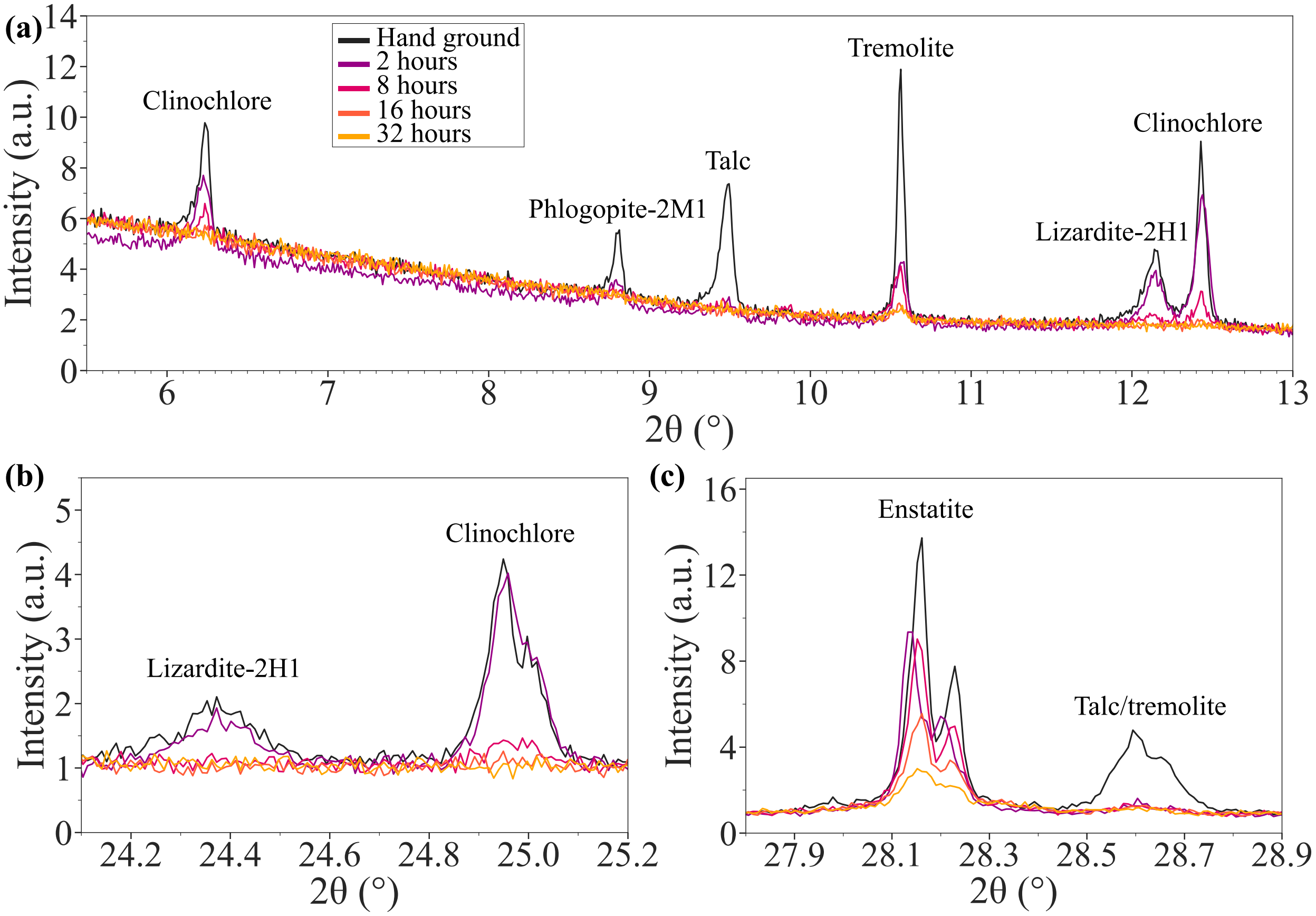

**Figure 4.** Comparison of laboratory X-ray diffraction patterns for different milling times of olivine showing peaks associated with select impurity phases.

**Table 2.** Mineral phases identified in hand ground olivine, with their chemical formulas, weight percents, Mohs hardness, and location of FTIR O-H stretching band. Weight percents are from Rietveld refinement of synchrotron X-ray diffraction data (see Figure S1 and Table S1). Chemical formulas for forsterite and enstatite are from the refinement, and all others are from the ICSD structures used in the refinement. Note that the accuracy of a Rietveld refinement of synchrotron data is ~1 wt%, [27] with lower accuracy for powders containing large crystallites due to the effects of preferred orientation, as will be the case here for hand ground olivine.

| Mineral | Chemical formula | Wt% | Mohs hardness [31] | FTIR O-H stretching band ($cm^{-1}$) |
| --- | --- | --- | --- | --- |
| Forsterite | $(Mg_{0.941}Fe_{0.059})_2(SiO_4)$ | 87.4 | 7 | - |
| Enstatite | $(Mg_{0.893}Fe_{0.107})SiO_3$ | 7.2 | 5-6 | - |
| Tremolite | $(Ca_{1.97}Na_{0.012}Fe_{0.018})Mg_5((Si_8O_{22})(OH)_2)$ | 2.0 | 5-6 | 3673 [32] |
| Phlogopite-2M1 | $K(Mg_{2.36}Fe_{0.64})(Si_4O_{10}(O(OH)))$ | 0.2 | 2-3 | 3702 [33] |
| Lizardite-2H1 | $Mg_3(Si_2O_5)(OH)_4$ | 0.9 | 2.5 | 3684 [34] |
| Clinochlore | $(Mg_{2.96}Fe_{1.69}Al_{1.28})(Si_{2.62}Al_{1.38})O_{10}(OH)_8$ | 1.9 | 2-2.5 | 3675, 3583, 3428 [35] |
| Talc | $Mg_3(OH)_2(Si_4O_{10})$ | 0.4 | 1 | 3677, 3661, 3644 [35] |

After hydrothermal treatment of olivine, the laboratory XRD patterns of olivine milled for 32 hours and then heated with and without water were compared and found to be effectively identical. Therefore, FTIR has been employed to gain a deeper understanding of the potential effect of milling and hydrothermal treatment on olivine. Figure 5 compares the FTIR spectra of hand ground olivine and 32 hour olivine before and after being heated with and without water from 4000 to 550 $cm^{-1}$. In the hand ground sample, there is a sharp peak at 3684 $cm^{-1}$ assigned to O-H stretching in the hydrous silicate impurity phases (tremolite, phlogopite-2M1, lizardite-2H1, clinochlore, talc), each of which have a sharp peak in this region, as listed in Table 2. After 32 hours of milling, this peak disappears and creates a much broader, shallow band from ~3700-2800 $cm^{-1}$. This change in the FTIR spectrum is consistent with literature on grinding of crystalline talc to form amorphous talc [36]. We therefore hypothesize that extensive ball milling amorphizes the hydrous silicate phases thus affecting the -O-H stretching mode. The sharp peak at 3684 $cm^{-1}$ does not reappear after heating with or without water. No changes from milling or hydrothermal treatment are observed in other regions of the FTIR spectrum, as these regions are found to be dominated by signal from the forsterite phase.

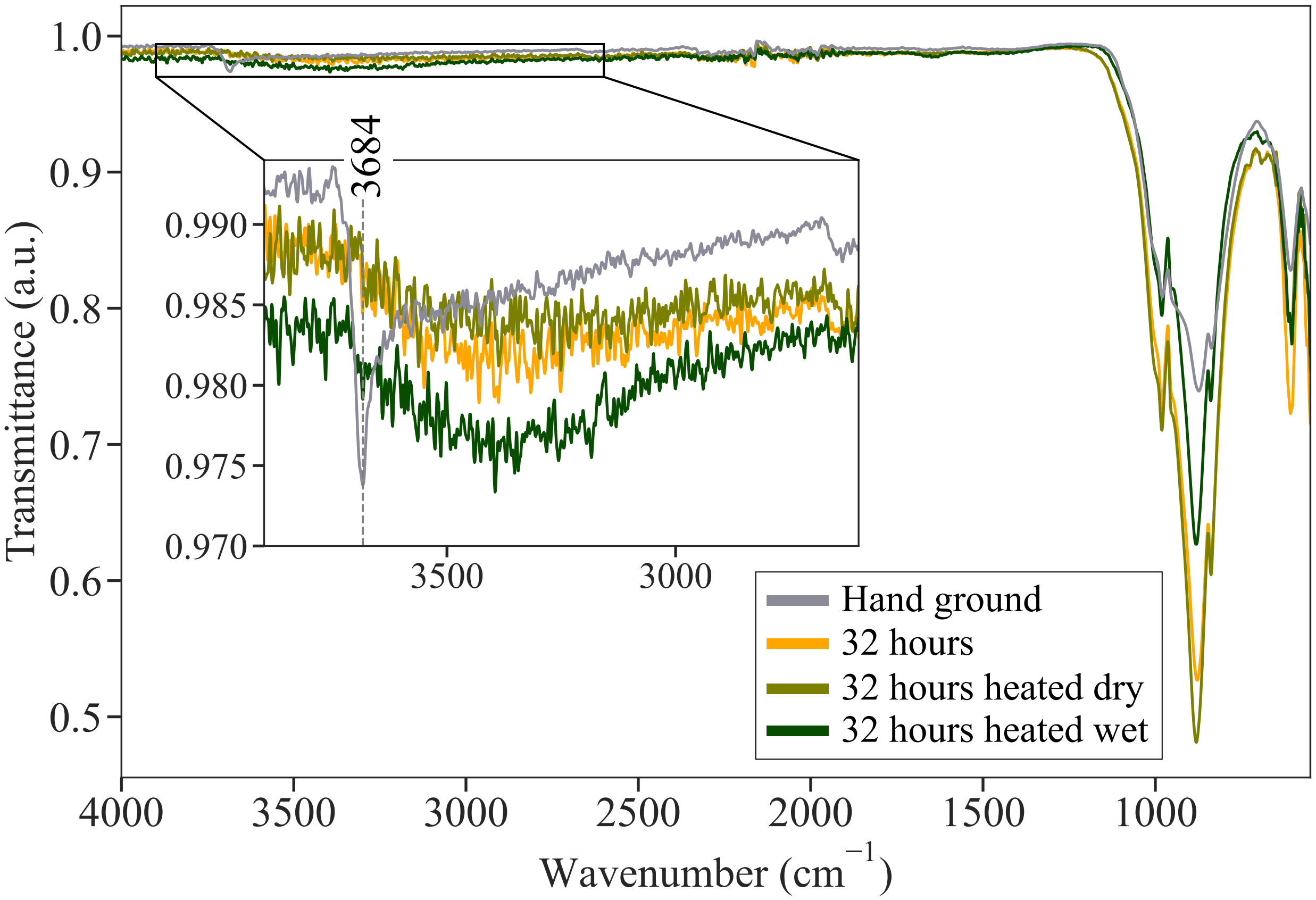

**Figure 5.** Fourier-transform infrared spectra from 4000-550 $cm^{-1}$, with a zoom of 3900-2600 $cm^{-1}$, for hand ground olivine and the 32 hours milled, 32 hours milled heated dry, and 32 hours milled heated wet samples.

Figure 6 displays the TGA data for hand ground olivine and 32 hour olivine before and after being heated with and without water, showing the normalized weight loss data in (a) and the DTG data in (b). Note that the hand ground sample DTG curve contains spikes due to the presence of large particles. The TGA data show that milling for 32 hours does not significantly change the total weight loss over the temperature range 30-900 °C but rather moves the weight loss region to lower temperatures (comparing the grey and yellow curves in Figure 6a). In the hand ground sample, the main weight loss event is a well-defined peak in the DTG curve centered around 700 °C, but after milling for 32 hours, this weight loss region spreads to a much wider temperature range of ~100-700 °C. This behavior is consistent with prior work on tremolite ground dry in a rotary mill at 900 rpm, in which increasing the grinding time from 30 s to 10 min shifted the dehydroxylation DTG peak 130 °C lower and changed the peak shape from sharp to broad [37].

When the 32 hour sample is heated without water, the TGA pattern remains essentially unchanged. However, after the 32 hour sample undergoes hydrothermal treatment, the total weight loss from 110-900 °C nearly triples from ~0.81% to ~2.16% (quantification starting at 110 °C to exclude differences in adsorbed water). The DTG data show that the hydrothermal treatment creates a new weight loss event centered around 400 °C, confirming the presence of chemically bound water. This weight loss event is characteristic of both brucite ($Mg(OH)_2$) and magnesium silicate hydrate (M-S-H) gel [38], however, since no Bragg peaks appear in the XRD pattern, it is presumed to be associated with a highly disordered or completely amorphous phase. Given that the characteristic weight loss event for brucite dehydroxylation is expected to be much sharper than that of M-S-H [39], the DTG data in Figure 6b are more reminiscent of M-S-H than brucite.

The difference in TGA weight loss from 250-900 °C between the 32 hours heated wet and 32 hours heated dry samples (0.55 wt%) can be used to roughly estimate the presumed M-S-H content formed during hydrothermal treatment. This temperature range corresponds to the dehydroxylation of silanol (Si-OH) and magnesium hydroxyl (Mg-OH) groups in M-S-H [39]. The hydroxyl content of M-S-H depends on the Mg/Si ratio, where a ratio of 1.0 is used in this investigation as a mid-range estimate, for which Bernard et al. reported 1.52 moles of bound hydroxyl groups (lost above 250 °C) per mole of Si [39]. Using this value, the 0.55 wt% weight loss corresponds to ~4.6 wt% M-S-H in the 32 hours heated wet sample.

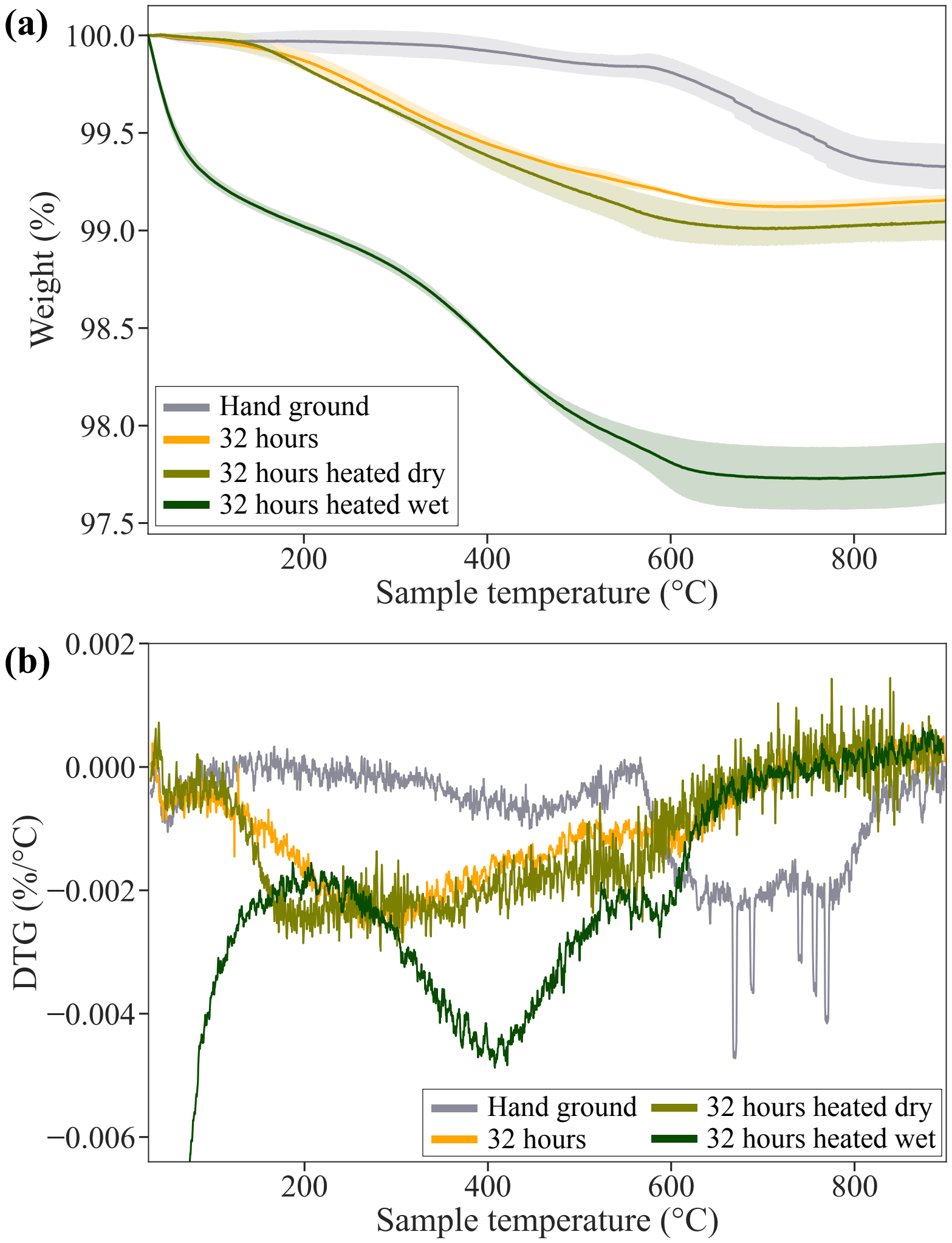

**Figure 6.** Thermogravimetry (TG) data showing (a) weight and (b) derivative TG (DTG) data as a function of sample temperature for hand ground olivine and the 32 hours milled, 32 hours milled heated dry, and 32 hours milled heated wet samples.

Additional insight on this newly formed phase in the 32 hours heated wet sample has been obtained using SXRD and SAXS. Figure 7 shows SXRD patterns of the 32 hours samples (milled, milled heated dry, milled heated wet), including an inset for the Q range of 0.35-1.1 $Å^{-1}$. In contrast with the XRD data in Figure 4, the SXRD pattern shows that a small talc peak does remain after 32 hours of milling, which indicates that mechanical amorphization of talc is not fully complete at 32 hours under the milling conditions employed in this investigation. SXRD data of the 32 hours heated wet sample shows increased scattering at low Q (0.37-0.72 $Å^{-1}$) compared to 32 hours and 32 hours heated dry, which is another indicator of the likely emergence of M-S-H after hydrothermal treatment and agrees with the presence of a TGA weight loss event centered around 400 °C [40,41]. SAXS has been employed to fully probe the low Q range, where the SAXS patterns shown in Figure 8 confirm the presence of significant additional scattering between 0.02-0.3 $Å^{-1}$ for the 32 hour heated wet sample. This corresponds to approximate feature sizes of 2-32 nm (using $d = 2\pi/Q$ relationship, where d is the feature size in Å and Q is the scattering vector magnitude in $Å^{-1}$). These features are on the same order of magnitude as the polydisperse spherical globules that are reported to comprise the basic building blocks of the M-S-H network, having average radii of ~17 Å (1.7 nm) [42]. M-S-H has also been reported to possess mesopores of 2-50 nm in size, which aligns with the SAXS data collected here [39]. We can therefore reasonably conclude that the amorphized impurity phases dissolve in water during the hydrothermal treatment and precipitate a hydrous gel phase resemblant of M-S-H. M-S-H is a poorly crystalline/amorphous gel that forms when dissolved $Mg^{2+}$ ions and aqueous silica react in solution [43].

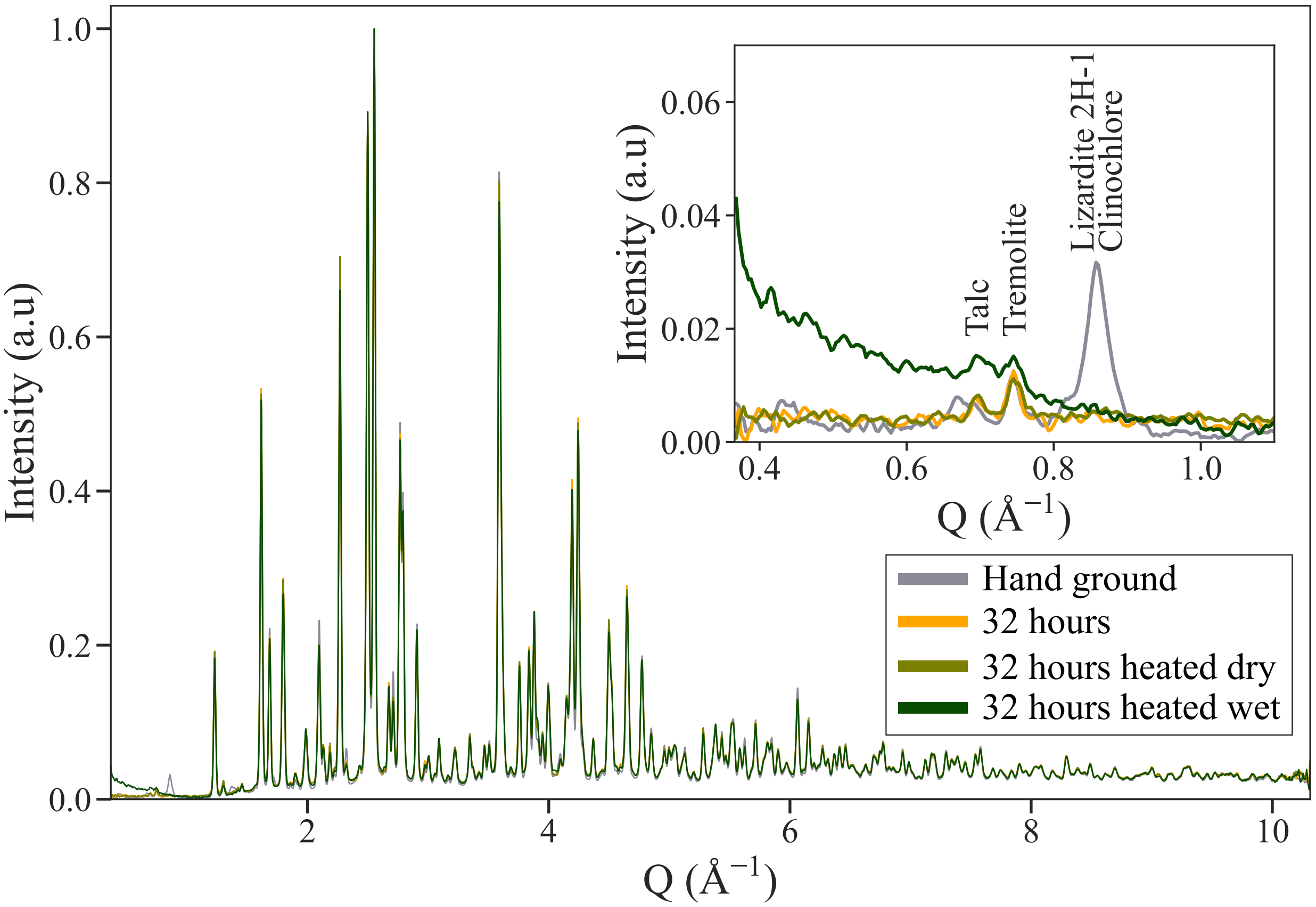

**Figure 7.** Synchrotron X-ray diffraction patterns of olivine milled for 32 hours and heated with and without water.

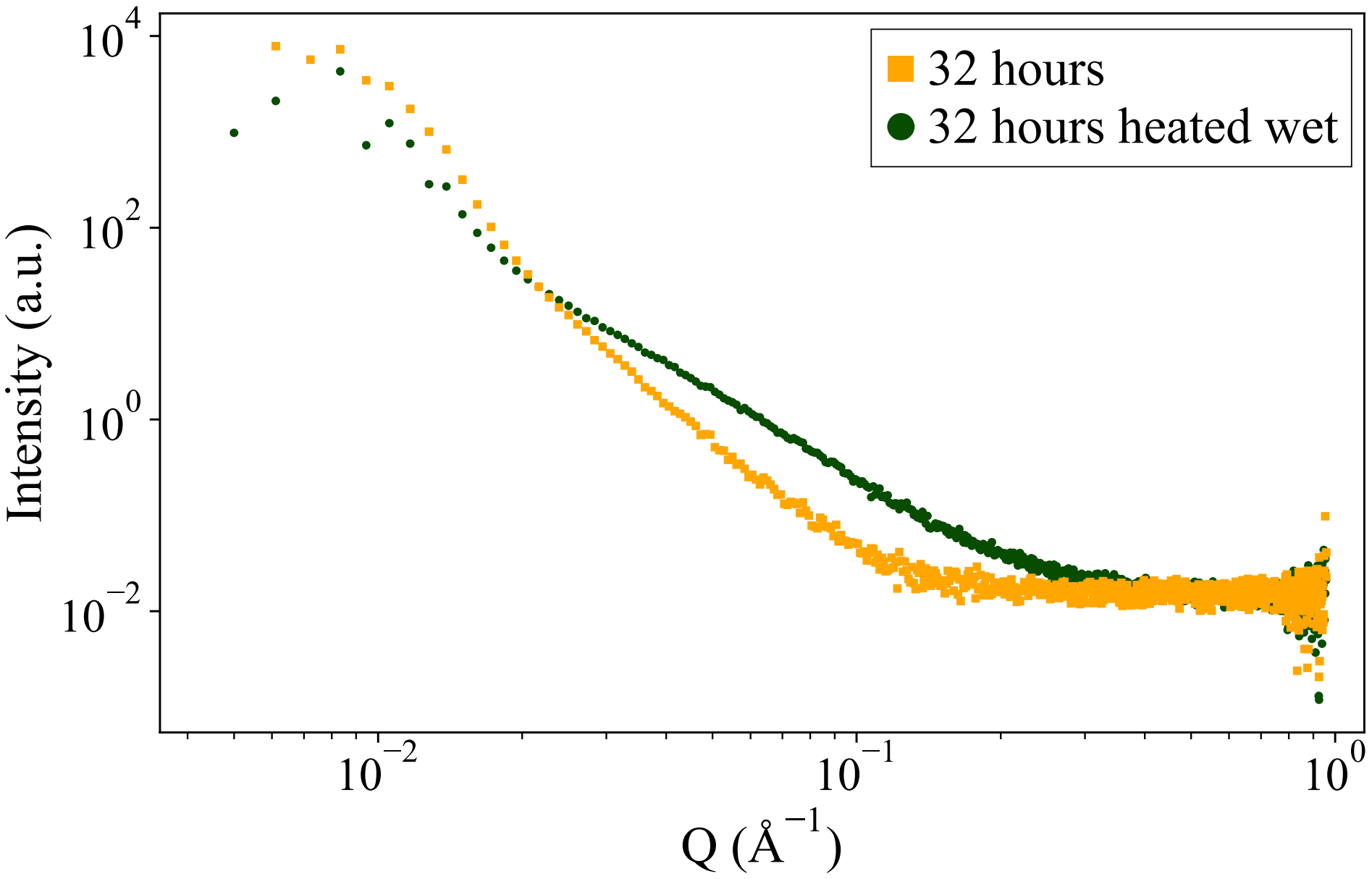

**Figure 8.** Small-angle X-ray scattering data of 32 hour milled olivine before and after hydrothermal treatment.

Figure 9 shows SEM images of the mineral surface of the 32 hours milled sample (a and b) and 32 hours heated wet (c and d). From these images it is clear that the 32 hours heated wet sample surface is covered in a web-like honeycomb layer that is absent from the 32 hours milled sample. This morphology is distinct from that of an olivine leached surface layer, where literature images show the formation of etch pits on the surface of olivine partially dissolved in acid [44]. Moreover, the web-like honeycomb layer contrasts with the known morphology of amorphous silica-rich surface layers consisting of spherical amorphous silica particles, which sometimes are observed during olivine dissolution in acid [45]. Although the typical morphology of bulk M-S-H tends to be more dense or globular [42,46–48], M-S-H with comparable web-like honeycomb morphology has been reported in the past [49,50]. As such, the morphology observed only on the surface of the 32 hours heated wet sample is therefore attributed to the newly formed M-S-H and is consistent with the greatly increased surface area of this sample (see Table 3).

EDS analysis (Figures S2-S4) of these samples also provides a semi-quantitative Mg/Si molar ratio for the outer layer of the sample: 1.56 for 32 hours milled, 1.49 for 32 hours heated dry, and 1.09 for 32 hours heated wet. Forsteritic olivine typically has a Mg/Si molar ratio of ~1.8, and the mineral impurities in this olivine source have approximate Mg/Si molar ratios ranging from 0.59 to 1.50, so the measured 1.49-1.56 for the samples not subjected to hydrothermal treatment is expected. For 32 hours heated wet, the 1.09 measured Mg/Si ratio is in agreement with that of M-S-H, which typically has Mg/Si ranging from 0.8 to 1.3 [51].

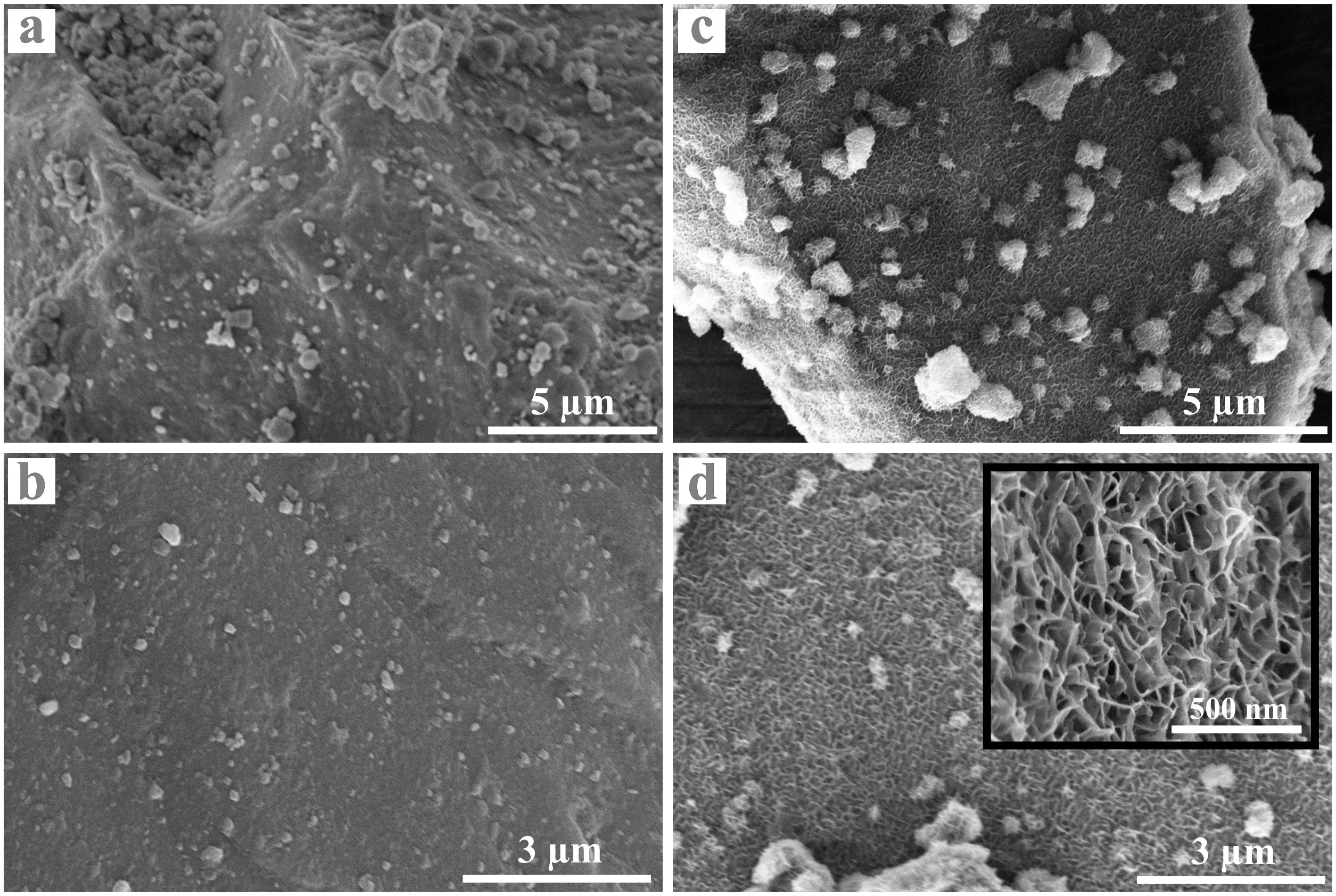

**Figure 9.** Scanning electron microscopy images showing the mineral surface of (a and b) 32 hours milled sample at 10 kV, and the 32 hours milled heated wet sample (c) at 10 kV and (d) 5 kV.

### ***3.3 Effect of milling and hydrothermal treatment on dissolution rate in sulfuric acid***

Understanding and accelerating the kinetics of olivine dissolution is critical for optimizing its use in carbon mineralization applications. Here, dissolution experiments were performed to assess the effect of extensive milling and hydrothermal treatment on the rate of release of $Mg^{2+}$ from olivine in pH 2 sulfuric acid solution. These experiments compared the as received olivine (0 hours) to 32 hours milled, 32 hours milled heated dry, and 32 hours milled heated wet. From the $Mg^{2+}$ concentration data as a function of time, displayed in Figure 10, the dissolution rate (r) has been calculated using Equation 1, where r is the dissolution rate, c is $Mg^{2+}$ concentration in mol/L, t is time in seconds, V is volume in L, A is specific surface area in $cm^2/g$, g is the sample mass in g, and v is the stoichiometric coefficient. The term dc/dt is the slope of the linear trend line of the fits displayed in Figure 10. Note the nonzero x-intercept of the trend line, particularly for the three 32 hour samples, which show a much higher rate of $Mg^{2+}$ release during the initial 30 minutes due to the large population of very fine particles (< 1 μm) created from extensive milling (see Figure 1). The overall stoichiometric coefficient (i.e., Mg/Si molar ratio) of the olivine source is calculated to be 1.785 based on the chemical composition provided by the supplier.

$$r = \frac{\frac{dc}{dt} V}{Agv} \quad [1]$$

The specific surface area (SSA, measured using BET), dissolution rate (r), and corresponding log(r) are reported in Table 3. The dissolution rates of all four samples (log(r) = -13.40 to -12.06) fall at or below the lower end of the range compiled by Oelkers et al. for forsterite in pH 2 acid at ambient temperature (log(r) = -12 to -10.5) [12]. Nevertheless, milling for 32 hours not only doubled the SSA, from 0.83 to 1.66 $m^2/g$, but also increased the dissolution rate (normalized to SSA) by a factor of ~3.2. This finding is consistent with research by Kim et al., who demonstrated that ball milling serpentine (an impurity phase in this olivine) amorphized the structure and rendered it more reactive in sulfuric acid [52]. In that work, 100% of Mg was extracted in 1 N $H_2SO_4$ after 5 minutes for the serpentine that had been milled for 4 hours, compared to ~12% in the sample that had not been milled [52]. Our increased dissolution rate finding is also supported by the principle that mechanical amorphization of crystalline minerals stores energy in the mineral lattice and lowers the activation energy for dissolution [29].

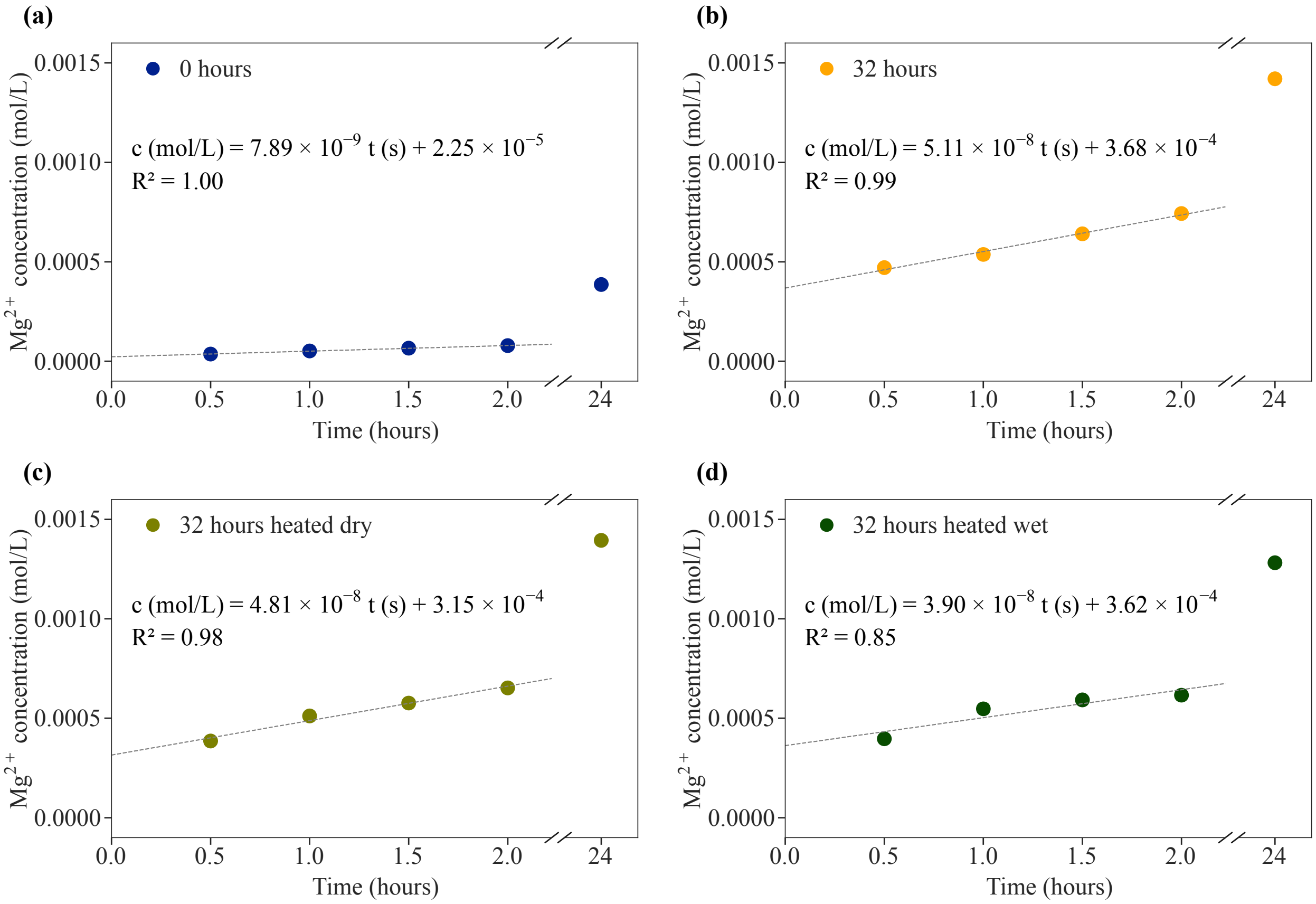

**Figure 10.** Inductively coupled plasma mass spectroscopy measurements of $Mg^{2+}$ concentration during dissolution experiments. Dashed lines are linear fits to the 0.5 to 2.0 h data. The time reported for each sample denotes the milling time.

**Table 3.** Specific surface area (SSA) measured using BET and the calculated dissolution rate (r) and log(r) for each sample, using Equation 1. For 32 hours heated wet, the dissolution rate and log(r) are also calculated using SSA of 32 hours (1.66 $m^2$/g) and listed in parentheses.

| Sample name | SSA ($m^2$/g) | Dissolution rate (mol forsteritic olivine/$cm^2$/s) (r) | log(r) |
| --- | --- | --- | --- |
| 0 hours | 0.83 | $2.66 \times 10^{-13}$ | -12.57 |
| 32 hours | 1.66 | $8.62 \times 10^{-13}$ | -12.06 |
| 32 hours heated dry | 1.70 | $7.93 \times 10^{-13}$ | -12.10 |
| 32 hours heated wet | 27.18 | $4.02 \times 10^{-14}$ ($6.59 \times 10^{-13}$) | -13.40 (-12.18) |

Dry heating of the 32 hours milled olivine has a negligible effect on SSA and dissolution rate. However, hydrothermal treatment of the 32 hours milled olivine increases the SSA value from 1.66 to 27.18 $m^2/g$ (a ~16× increase), which provides further supporting evidence of the formation of the mesoporous M-S-H phase since pure M-S-H has been reported to have a SSA of 194-406 $m^2/g$ [39]. While hydrothermal treatment significantly increased the SSA of 32 hours milled olivine, this did not correlate to an increased dissolution rate. When normalized to the SSA, hydrothermal treatment decreased the dissolution rate by 95% compared with the 32 hour milled sample (24% when normalized to the SSA of the 32 hours sample). We therefore postulate that the M-S-H created during hydrothermal treatment forms a passivating layer on the surface of particles and subsequently hinders dissolution. Interestingly, M-S-H itself is thermodynamically unstable below pH 8, but to the best of our knowledge, dissolution rates of M-S-H in acidic conditions have yet to be studied [53]. It may be possible that acid exposure leads to the leaching of $Mg^{2+}$ from M-S-H, leaving behind an amorphous silica-rich surface layer that passivates the surface.

Figure 11 shows the Mg/Fe molar ratio in solution during the sulfuric acid dissolution experiments from 0 to 2 hours, along with an additional data point at 24 hours. For the 0 hours milled sample, the Mg/Fe ratio starts at ~22 and increases to ~31 over the course of the experiment. These values exceed both the ratio of ~16 expected from congruent dissolution of the forsterite phase (Table 2) and the ratio of ~13 expected from the bulk mineral composition (Table 1). After 32 hours of milling, the Mg/Fe molar ratio increases to just above 40 and is unchanged by dry heating or hydrothermal treatment. In contrast to the 0 hours milled sample, the Mg/Fe ratio for all 32 hours milled samples remains roughly constant over 24 hours. Mg is therefore released preferentially relative to Fe in all samples, most strongly after milling.

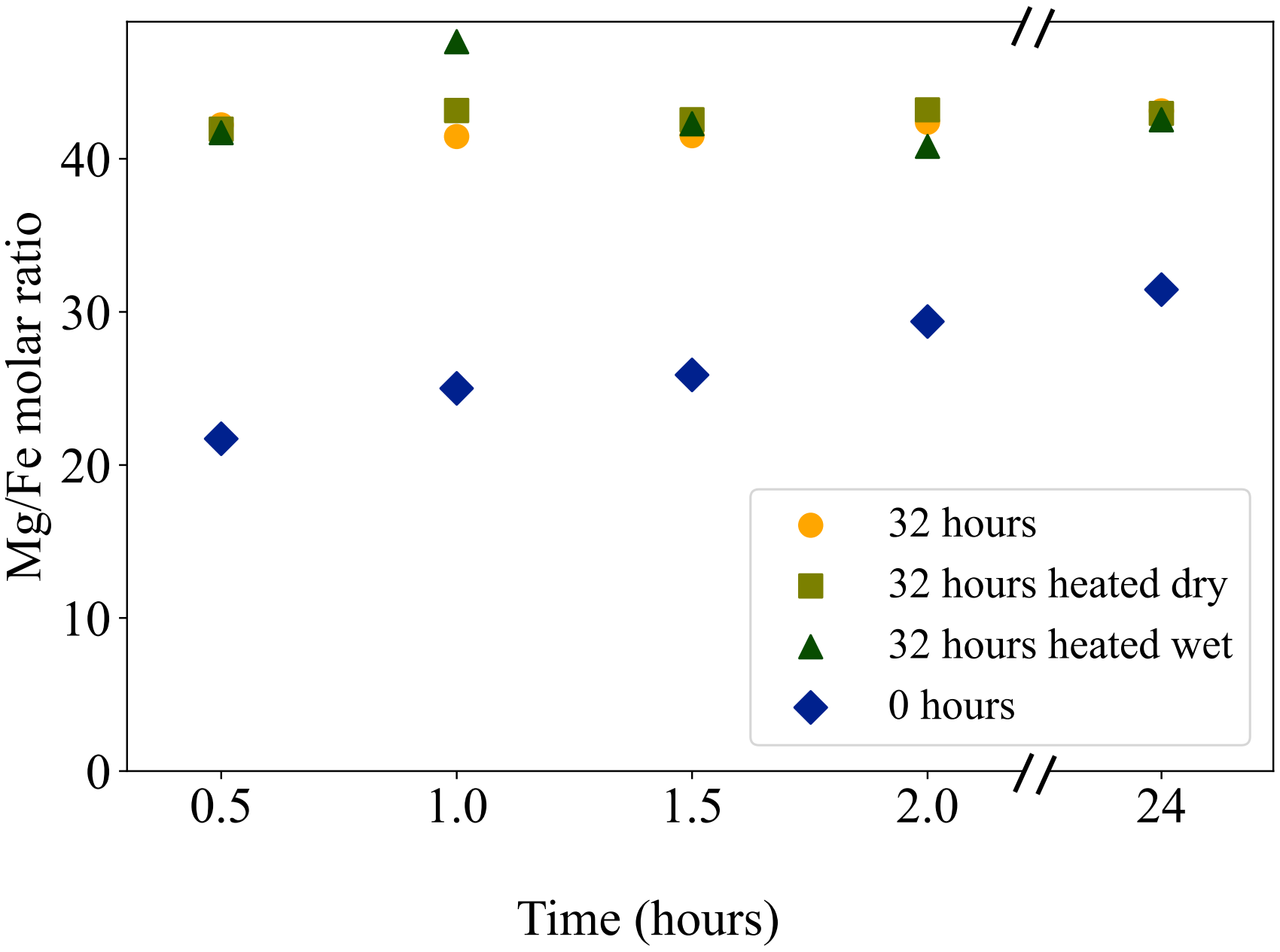

**Figure 11.** Mg/Fe molar ratio in solution during sulfuric acid dissolution experiments 0-24 hours, based on inductively coupled plasma mass spectroscopy measurements. Samples measured were as-received olivine (0 hours), 32 hours milled, 32 hours milled heated dry, and 32 hours milled heated wet.

Figure 12 schematically summarizes the effects of extensive milling and hydrothermal treatment on natural forsteritic olivine. In particular, it is seen that milling not only reduces the overall particle size of the powder but also causes amorphization of the impurity phases (i.e., enstatite and the hydrous silicates). As a result, the subsequent dissolution experiment measures an elevated dissolution rate (×3.2) even after being normalized to surface area. At first glance from typical XRD data (SXRD in this investigation in Figure 7), the contributions from the impurity phases may have erroneously been thought to be minimal and thus ignored. However, this investigation demonstrates the importance of accounting for any impurity phases, especially when mechanical treatment is employed. The second important finding of this investigation is that milling followed by hydrothermal treatment under partial saturation conditions of forsteritic olivine can lead to the formation of M-S-H. This M-S-H phase acts in a similar way to the passivating amorphous silica-rich surface layers that can form during olivine dissolution and carbonation, which coat mineral surfaces and slow the transport of $Mg^{2+}$ ions between the mineral surface and the solution, thereby lowering dissolution rates by 2-5 orders of magnitude [21,54]. Hence, milling of olivine followed by oven drying of wet powder should be avoided if the aim is to increase overall reactivity of the material.

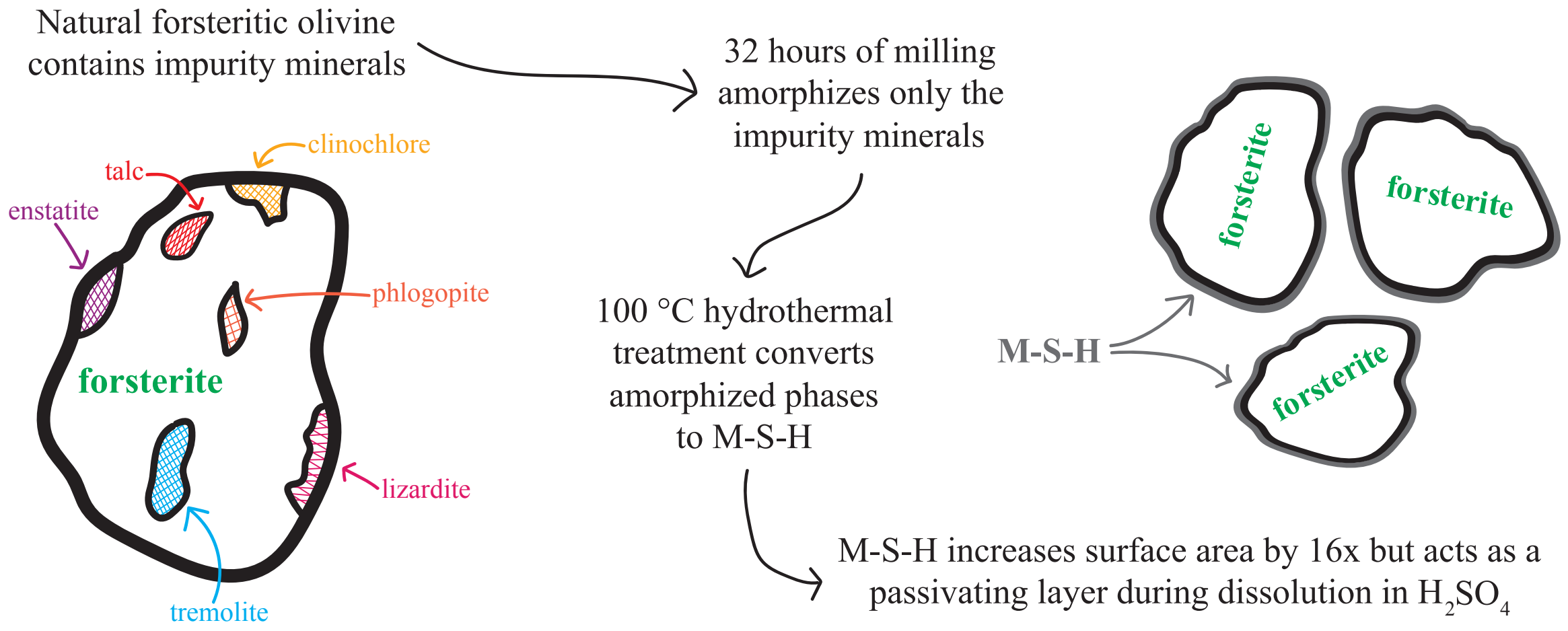

**Figure 12.** Graphical depiction of the combined effect of extensive milling and hydrothermal treatment under partial saturation conditions on natural forsteritic olivine.

## 4. Conclusions

This study investigated the combined effect of mechanical activation and low-temperature partially saturated hydrothermal treatment on forsteritic olivine, focusing on understanding how these processes alter the impurity phases present in natural olivine. Olivine was ball milled for up to 32 hours and characterized using laser diffraction and laboratory XRD. The 32 hour olivine sample was then subjected to hydrothermal treatment (100 °C, 24 hours) and further characterized using FTIR, TGA, BET, SXRD, SAXS, and SEM-EDS. Finally, far-from-equilibrium dissolution experiments in pH 2 sulfuric acid were performed to quantify the effect of these treatments on the rate of $Mg^{2+}$ release. Laboratory XRD analysis revealed that while milling did not alter the forsterite crystal structure, it progressively amorphized the impurity phases, with Bragg peaks for softer minerals disappearing more rapidly than harder phases. FTIR confirmed this finding with the loss of the crystalline O-H stretching vibrational mode after 32 hours of milling. TGA data showed that hydrothermal treatment of the 32 hour sample approximately tripled the amount of chemically bound water and created a new weight loss event centered around 400 °C, which suggested the formation of the gel phase M-S-H. SXRD and SAXS data confirmed the emergence of M-S-H after hydrothermal treatment. Additionally, BET measurements showed a ~16× increase in the specific surface area after hydrothermal treatment, which further supports the formation of M-S-H.

Dissolution experiments in pH 2 sulfuric acid showed that 32 hours of milling increased the surface-area-normalized dissolution rate by a factor of ~3.2 compared to the 0 hour olivine. However, hydrothermal treatment decreased the dissolution rate by 95% (24% when normalized to the SSA of the 32 hours sample), indicating that the newly formed M-S-H acted as a passivating layer, hindering $Mg^{2+}$ release. These results highlight that the impurity phases present in natural forsteritic olivine, while a relatively small fraction of the total material, play an important role in far-from-equilibrium olivine dissolution rates after relatively mild processing conditions. The formation of M-S-H from amorphized impurity phases during this low temperature hydrothermal treatment has implications for the practical use of mechanically activated olivine for carbon mineralization. Future work should focus on understanding the range of processing conditions that form M-S-H and investigating the long-term evolution of this passivating phase as the carbon mineralization reaction progresses.

## CRediT authorship contribution statement

**Jordan Mravca-Bailey**: Conceptualization, Methodology, Investigation, Visualization, Writing - Original Draft. **Claire E. White**: Methodology, Writing - Review & Editing, Supervision, Funding acquisition.

## Declaration of competing interest

The authors declare no competing interests.

## Acknowledgments

This work was financially supported by funding from the Andlinger Center for Energy and the Environment at Princeton University. The authors also acknowledge the use of the Imaging and Analysis Center (IAC) operated by the Princeton Materials Institute at Princeton University, which is supported in part by the Princeton Center for Complex Materials (PCCM), a National Science Foundation (NSF) Materials Research Science and Engineering Center (MRSEC; DMR-2011750). This research used beamline 28-ID-1 of the National Synchrotron Light Source II, a U.S. Department of Energy (DOE) Office of Science User Facility operated for the DOE Office of Science by Brookhaven National Laboratory under Contract No. DE-SC0012704. The authors would also like to thank Dr. Stefania Gili for her assistance with collecting ICP-MS data.

## References

[1] T. Stocker, D. Qin, G. Plattner, L. Alexander, S. Allen, N. Bindoff, F. Bréon, J. Church, U. Cubasch, S. Emori, P. Forster, P. Friedlingstein, N. Gillett, J. Gregory, D. Hartmann, E. Jansen, B. Kirtman, R. Knutti, K. Krishna Kumar, P. Lemke, J. Marotzke, V. Masson-Delmotte, G. Meehl, I. Mokhov, S. Piao, V. Ramaswamy, D. Randall, M. Rhein, M. Rojas, C. Sabine, D. Shindell, L. Talley, D. Vaughan, S. Xie, Technical Summary. In: Climate Change 2013: The Physical Science Basis. Contribution of Working Group I to the Fifth Assessment Report of the Intergovernmental Panel on Climate Change, Cambridge, United Kingdom and New York, NY, USA, 2013.

[2] P. Falkowski, R.J. Scholes, E. Boyle, J. Canadell, D. Canfield, J. Elser, N. Gruber, K. Hibbard, P. Högberg, S. Linder, F.T. Mackenzie, B. Moore III, T. Pedersen, Y. Rosenthal, S. Seitzinger, V. Smetacek, W. Steffen, The global carbon cycle: A test of our knowledge of Earth as a system, Science (1979). 290 (2000) 291–296. https://doi.org/10.1126/science.290.5490.291.

[3] Paris Agreement to the United Nations Framework Convention on Climate Change, 2015.

[4] W. Seifritz, $CO_2$ disposal by means of silicates, Nature 345 (1990) 486. https://doi.org/10.1038/345486b0.

[5] K.S. Lackner, C.H. Wendt, D.P. Butt, E.L. Joyce, D.H. Sharp, Carbon dioxide disposal in carbonate minerals, Energy 20 (1995) 1153–1170. https://doi.org/10.1016/0360-5442(95)00071-N.

[6] D.J. Beerling, E.P. Kantzas, M.R. Lomas, P. Wade, R.M. Eufrasio, P. Renforth, B. Sarkar, M.G. Andrews, R.H. James, C.R. Pearce, J.F. Mercure, H. Pollitt, P.B. Holden, N.R. Edwards, M. Khanna, L. Koh, S. Quegan, N.F. Pidgeon, I.A. Janssens, J. Hansen, S.A. Banwart, Potential for

large-scale $CO_2$ removal via enhanced rock weathering with croplands, Nature 583 (2020) 242–248. https://doi.org/10.1038/s41586-020-2448-9.

[7] Negative Emissions Technologies and Reliable Sequestration: A Research Agenda, National Academies Press, Washington, D.C., 2019. https://doi.org/10.17226/25259.

[8] J.M. Matter, P.B. Kelemen, Permanent storage of carbon dioxide in geological reservoirs by mineral carbonation, Nat. Geosci. 2 (2009) 837–841. https://doi.org/10.1038/ngeo683.

[9] A. Sanna, M. Uibu, G. Caramanna, R. Kuusik, M.M. Maroto-Valer, A review of mineral carbonation technologies to sequester $CO_2$, Chem. Soc. Rev. 43 (2014) 8049–8080. https://doi.org/10.1039/C4CS00035H.

[10] A.M. Chaka, A.R. Felmy, Ab initio thermodynamic model for magnesium carbonates and hydrates, J. Phys. Chem. A 118 (2014) 7469–7488. https://doi.org/10.1021/jp500271n.

[11] Q. Chen, J.P.M. Trusler, Olivine dissolution kinetics at elevated temperatures and pressures, Chem. Eng. J. 525 (2025) 169095. https://doi.org/10.1016/j.cej.2025.169095.

[12] E.H. Oelkers, J. Declercq, G.D. Saldi, S.R. Gislason, J. Schott, Olivine dissolution rates: A critical review, Chem. Geol. 500 (2018) 1–19. https://doi.org/10.1016/j.chemgeo.2018.10.008.

[13] R.A. Kleiv, M. Thornhill, The effect of mechanical activation in the production of olivine surface area, Miner. Eng. 89 (2016) 19–23. https://doi.org/10.1016/j.mineng.2016.01.003.

[14] E. Turianicová, P. Baláž, Ľ. Tuček, A. Zorkovská, V. Zeleňák, Z. Németh, A. Šatka, J. Kováč, A comparison of the reactivity of activated and non-activated olivine with $CO_2$, Int. J. Miner. Process. 123 (2013) 73–77. https://doi.org/10.1016/j.minpro.2013.05.006.

[15] T.A. Haug, R.A. Kleiv, I.A. Munz, Investigating dissolution of mechanically activated olivine for carbonation purposes, Appl. Geochem. 25 (2010) 1547–1563. https://doi.org/10.1016/j.apgeochem.2010.08.005.

[16] S. Atashin, J.Z. Wen, R.A. Varin, Investigation of milling energy input on structural variations of processed olivine powders for $CO_2$ sequestration, J. Alloys Compd. 618 (2015) 555–561. https://doi.org/10.1016/j.jallcom.2014.08.142.

[17] C.A. Summers, D.C. Dahlin, G.E. Rush, W.K. O’Connor, S.J. Gerdemann, Grinding methods to enhance the reactivity of olivine, Min. Metall. Explor. 22 (2005) 140–144. https://doi.org/10.1007/BF03403128.

[18] I. Rigopoulos, K.C. Petallidou, M.A. Vasiliades, A. Delimitis, I. Ioannou, A.M. Efstathiou, T. Kyratsi, Carbon dioxide storage in olivine basalts: Effect of ball milling process, Powder Technol. 273 (2015) 220–229. https://doi.org/10.1016/j.powtec.2014.12.046.

[19] S. Lambart, S. Hamilton, O.I. Lang, Compositional variability of San Carlos olivine, Chem. Geol. 605 (2022) 120968. https://doi.org/10.1016/j.chemgeo.2022.120968.

[20] A. Neubeck, N.T. Duc, H. Hellevang, C. Oze, D. Bastviken, Z. Bacsik, N.G. Holm, Olivine alteration and $H_2$ production in carbonate-rich, low temperature aqueous environments, Planet. Space Sci. 96 (2014) 51–61. https://doi.org/10.1016/j.pss.2014.02.014.

[21] D. Daval, O. Sissmann, N. Menguy, G.D. Saldi, F. Guyot, I. Martinez, J. Corvisier, B. Garcia, I. Machouk, K.G. Knauss, R. Hellmann, Influence of amorphous silica layer formation on the dissolution rate of olivine at 90°C and elevated $pCO_2$, Chem. Geol. 284 (2011) 193–209. https://doi.org/10.1016/j.chemgeo.2011.02.021.

[22] O.S. Pokrovsky, J. Schott, Forsterite surface composition in aqueous solutions: a combined potentiometric, electrokinetic, and spectroscopic approach, Geochim. Cosmochim. Acta 64 (2000) 3299–3312. https://doi.org/10.1016/S0016-7037(00)00435-X.

[23] O. Sissmann, D. Daval, F. Brunet, F. Guyot, A. Verlaguet, Y. Pinquier, N. Findling, I. Martinez, The deleterious effect of secondary phases on olivine carbonation yield: Insight from time-resolved aqueous-fluid sampling and FIB-TEM characterization, Chem. Geol. 357 (2013) 186–202. https://doi.org/10.1016/j.chemgeo.2013.08.031.

[24] B.H. Toby, R.B. Von Dreele, *GSAS-II* : the genesis of a modern open-source all purpose crystallography software package, J. Appl. Crystallogr. 46 (2013) 544–549. https://doi.org/10.1107/S0021889813003531.

[25] D. Zagorac, H. Müller, S. Ruehl, J. Zagorac, S. Rehme, Recent developments in the Inorganic Crystal Structure Database: theoretical crystal structure data and related features, J. Appl. Crystallogr. 52 (2019) 918–925. https://doi.org/10.1107/S160057671900997X.

[26] J. Kano, F. Saito, Correlation of powder characteristics of talc during Planetary Ball Milling with the impact energy of the balls simulated by the Particle Element Method, Powder Technol. 98 (1998) 166–170. https://doi.org/10.1016/S0032-5910(98)00039-4.

[27] A.G. De la Torre, M.A.G. Aranda, Accuracy in Rietveld quantitative phase analysis of Portland cements, J. Appl. Crystallogr. 36 (2003) 1169–1176. https://doi.org/10.1107/S002188980301375X.

[28] N.J. Elton, P.D. Salt, Particle statistics in quantitative X-ray diffractometry, Powder Diffr. 11 (1996) 218–229. https://doi.org/10.1017/S0885715600009155.

[29] D. Tromans, J.A. Meech, Enhanced dissolution of minerals: stored energy, amorphism and mechanical activation, Miner. Eng. 14 (2001) 1359–1377. https://doi.org/10.1016/S0892-6875(01)00151-0.

[30] D. Wang, Y. Guo, K. Liang, K. Tao, Crystal structure of zirconia by Rietveld refinement, Sci. China Ser. A Math. 42 (1999) 80–86. https://doi.org/10.1007/BF02872053.

[31] J. Ralph, D. Von Bargen, P. Martynov, J. Zhang, X. Que, A. Prabhu, S.M. Morrison, W. Li, W. Chen, X. Ma, Mindat.org: The open access mineralogy database to accelerate data-intensive geoscience research, Am. Mineral. 110 (2025) 833–844. https://doi.org/10.2138/am-2024-9486.

[32] G. Della Ventura, R. Vigliaturo, R. Gieré, S. Pollastri, A. Gualtieri, G. Iezzi, Infra Red Spectroscopy of the Regulated Asbestos Amphiboles, Minerals 8 (2018) 413. https://doi.org/10.3390/min8090413.

[33] L. Aldega, J. Cuadros, A. Laurora, A. Rossi, Weathering of phlogopite to beidellite in a karstic environment, Am. J. Sci. 309 (2009) 689–710. https://doi.org/10.2475/08.2009.03.

[34] Y. Fuchs, J. Linares, M. Mellini, Mössbauer and infrared spectrometry of lizardite- 1T from Monte Fico, Elba, Phys. Chem. Miner. 26 (1998) 111–115. https://doi.org/10.1007/s002690050167.

[35] V. Šontevska, G. Jovanovski, P. Makreski, Minerals from Macedonia. Part XIX. Vibrational spectroscopy as identificational tool for some sheet silicate minerals, J. Mol. Struct. 834–836 (2007) 318–327. https://doi.org/10.1016/j.molstruc.2006.10.026.

[36] J. Liao, M. Senna, Thermal behavior of mechanically amorphized talc, Thermochim. Acta 197 (1992) 295–306. https://doi.org/10.1016/0040-6031(92)85028-T.

[37] A. Bloise, R. Kusiorowski, A.F. Gualtieri, The Effect of Grinding on Tremolite Asbestos and Anthophyllite Asbestos, Minerals 8 (2018) 274. https://doi.org/10.3390/min8070274.

[38] E. Bernard, B. Lothenbach, D. Rentsch, A. German, F. Winnefeld, Effect of carbonates on the formation of magnesium silicate hydrates, Mater. Struct. 55 (2022) 183. https://doi.org/10.1617/s11527-022-02018-3.

[39] E. Bernard, B. Lothenbach, C. Chlique, M. Wyrzykowski, A. Dauzères, I. Pochard, C. Cau-Dit-Coumes, Characterization of magnesium silicate hydrate (M-S-H), Cem. Concr. Res. 116 (2019) 309–330. https://doi.org/10.1016/j.cemconres.2018.09.007.

[40] T. Zhang, J. Zou, B. Wang, Z. Wu, Y. Jia, C.R. Cheeseman, Characterization of magnesium silicate hydrate (MSH) gel formed by reacting MgO and silica fume, Materials 11 (2018) 909. https://doi.org/10.3390/ma11060909.

[41] M. Tonelli, F. Martini, L. Calucci, E. Fratini, M. Geppi, F. Ridi, S. Borsacchi, P. Baglioni, Structural characterization of magnesium silicate hydrate: Towards the design of eco-sustainable cements, Dalton Trans. 45 (2016) 3294–3304. https://doi.org/10.1039/c5dt03545g.

[42] W.-S. Chiang, G. Ferraro, E. Fratini, F. Ridi, Y.-Q. Yeh, U.-S. Jeng, S.-H. Chen, P. Baglioni, Multiscale structure of calcium- and magnesium-silicate-hydrate gels, J. Mater. Chem. A 2 (2014) 12991–12998. https://doi.org/10.1039/C4TA02479F.

[43] D.R.M. Brew, F.P. Glasser, Synthesis and characterisation of magnesium silicate hydrate gels, Cem. Concr. Res. 35 (2005) 85–98. https://doi.org/10.1016/j.cemconres.2004.06.022.

[44] J. Van Herk, H.S. Pietersen, R.D. Schuiling, Neutralization of industrial waste acids with olivine — The dissolution of forsteritic olivine at 40–70°C, Chem. Geol. 76 (1989) 341–352. https://doi.org/10.1016/0009-2541(89)90102-2.

[45] H.E. King, O. Plümper, T. Geisler, A. Putnis, Experimental investigations into the silicification of olivine: Implications for the reaction mechanism and acid neutralization, Am. Mineral. 96 (2011) 1503–1511. https://doi.org/10.2138/am.2011.3779.

[46] M. Simoni, C.L. Woo, H. Zhao, D. Iuga, P. Svora, T. Hanein, H. Kinoshita, B. Walkley, Reaction mechanisms, kinetics, and nanostructural evolution of magnesium silicate hydrate (M-S-H) gels, Cem. Concr. Res. 174 (2023) 107295. https://doi.org/10.1016/j.cemconres.2023.107295.

[47] X. Luo, Y. Li, G. Zhang, Z. Guan, Microstructure and micromechanics of magnesium silicate hydrate cement, Cem. Concr. Res. 203 (2026) 108174. https://doi.org/10.1016/j.cemconres.2026.108174.

[48] G. Mármol, A. Fernández-Jiménez, M.-T. Blanco-Varela, I. García-Lodeiro, Carbonation and phase evolution in $MgO$-$SiO_2$ cements: Impact on strength, Molecules 30 (2025) 1072. https://doi.org/10.3390/molecules30051072.

[49] Y. Zhang, M. Nath, J. Wang, Y. Li, S.S. Zhang, T. Zhu, Z. Xue, J. Chen, Temperature-dependent rehydration of magnesium silicate hydrate (M-S-H): Development of no-cement binder through MD/DFT validation, Ceram. Int. 48 (2022) 7063–7070. https://doi.org/10.1016/j.ceramint.2021.11.265.

[50] Y. Jia, Y. Zou, X. Zou, Y. Jiang, F. Li, W. Ma, H. Yan, R. Hua, Effect of Aluminum Incorporation on the Reaction Process and Reaction Products of Hydrated Magnesium Silicate, Front. Mater. 8 (2022) 810535. https://doi.org/10.3389/fmats.2021.810535.

[51] E. Bernard, B. Lothenbach, D. Rentsch, I. Pochard, A. Dauzères, Formation of magnesium silicate hydrates (M-S-H), Phys. Chem. Earth 99 (2017) 142–157. https://doi.org/10.1016/j.pce.2017.02.005.

[52] D.-J. Kim, J.-S. Sohn, J.-G. Ahn, H.-S. Chung, Extraction of metals from mechanically milled serpentine, Geosyst. Eng. 11 (2008) 25–28. https://doi.org/10.1080/12269328.2008.10541281.

[53] H. Sreenivasan, E. Bernard, H.S. Santos, H. Nguyen, S. Moukannaa, A. Adediran, J.L. Provis, P. Kinnunen, A critical review of magnesium silicate hydrate (M-S-H) phases for binder applications, Cem. Concr. Res. 178 (2024) 107462. https://doi.org/10.1016/j.cemconres.2024.107462.

[54] H. Béarat, M.J. McKelvy, A.V.G. Chizmeshya, D. Gormley, R. Nunez, R.W. Carpenter, K. Squires, G.H. Wolf, Carbon Sequestration via Aqueous Olivine Mineral Carbonation: Role of

Passivating Layer Formation, Environ. Sci. Technol. 40 (2006) 4802–4808. https://doi.org/10.1021/es0523340.

# Combined effect of mechanical activation and hydrothermal treatment on forsteritic olivine

Jordan Mravca-Bailey[a,b], Claire E. White[a,b*]

[a] Department of Civil and Environmental Engineering, Princeton University, USA

[b] Andlinger Center for Energy and the Environment, Princeton University, USA

[*]Corresponding author.

## Supplementary Material

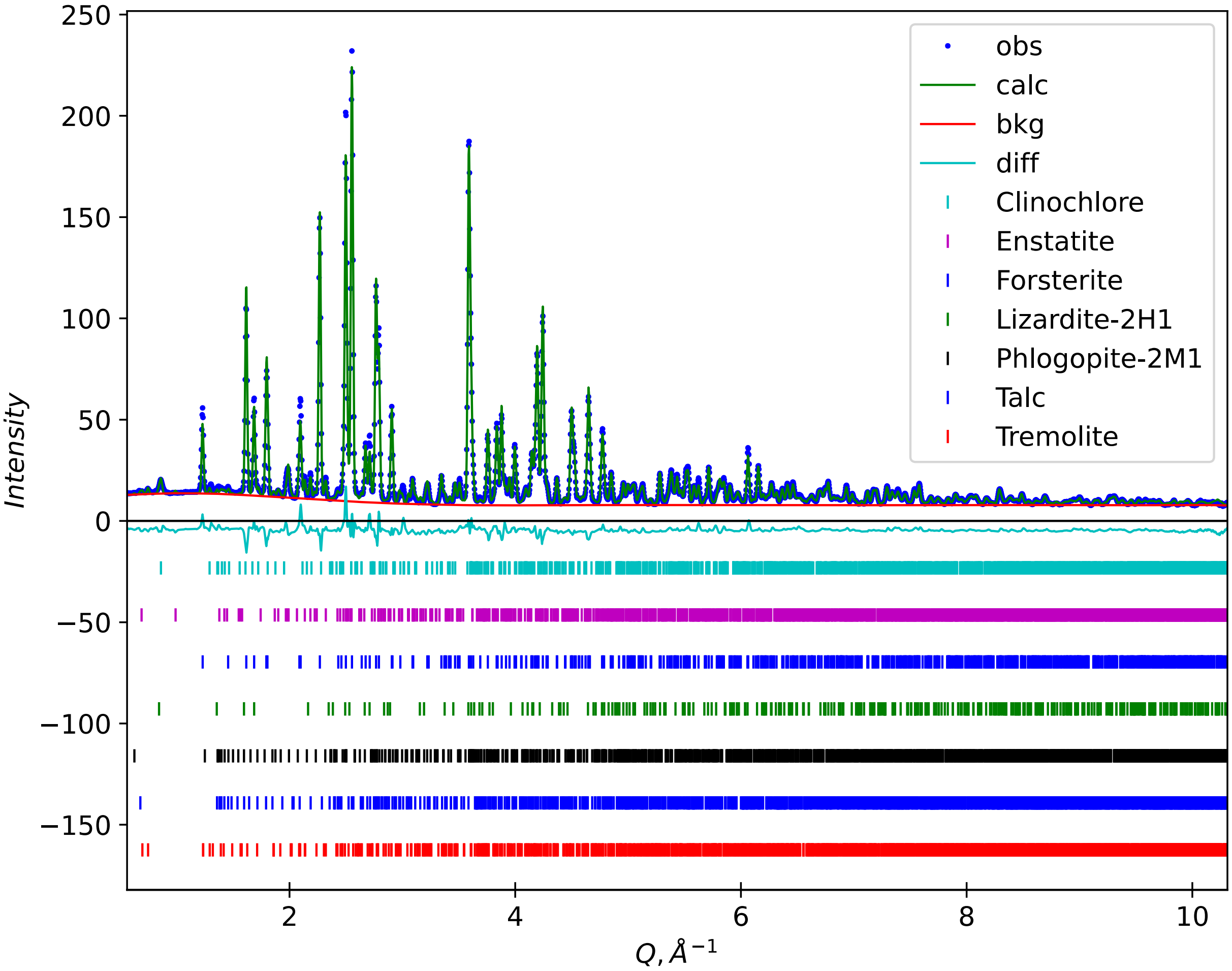

**Figure S1.** Rietveld refinement of hand ground olivine synchrotron X-ray diffraction data, showing the experimental data (obs), calculated pattern (calc), fitted background (bkg), and difference pattern (diff). Tick marks indicate the calculated reflection positions of each phase.

**Table S1.** Refined parameters from Rietveld refinement of hand ground olivine synchrotron X-ray diffraction data shown in Figure S1.

| Parameter | Value ± esd |
| --- | --- |
| $R_{wp}$ (%) | 6.64 |
| Forsterite weight fraction (wt%) | 87.37 ± 0.22 |
| Forsterite a (Å) | 4.7600 ± 0.0001 |
| Forsterite b (Å) | 10.2176 ± 0.0002 |
| Forsterite c (Å) | 5.9902 ± 0.0001 |
| Forsterite M1 Fe site fraction | 0.048 ± 0.005 |
| Forsterite M1 Mg site fraction | 0.952 ± 0.005 |
| Forsterite M2 Fe site fraction | 0.071 ± 0.004 |
| Forsterite M2 Mg site fraction | 0.929 ± 0.004 |
| Forsterite M1 Uiso ($Å^2$) | 0.0072 ± 0.0007 |
| Forsterite M2 Uiso ($Å^2$) | 0.0046 ± 0.0006 |
| Forsterite Si1 Uiso ($Å^2$) | 0.0058 ± 0.0004 |
| Forsterite O1-O3 Uiso ($Å^2$) | 0.0118 ± 0.0006 |
| Forsterite texture index J | 1.002 ± <0.001 |
| Enstatite weight fraction (wt%) | 7.24 ± 0.19 |
| Enstatite a (Å) | 18.245 ± 0.005 |
| Enstatite b (Å) | 8.837 ± 0.002 |
| Enstatite c (Å) | 5.184 ± 0.001 |
| Enstatite M1 Fe site fraction | 0.056 ± 0.042 |
| Enstatite M1 Mg site fraction | 0.944 ± 0.042 |
| Enstatite M2 Mg site fraction | 0.843 ± 0.032 |
| Enstatite M2 Fe site fraction | 0.157 ± 0.032 |
| Enstatite texture index J | 1.016 ± 0.006 |
| Tremolite weight fraction (wt%) | 2.01 ± 0.13 |
| Tremolite a (Å) | 9.829 ± 0.040 |
| Tremolite b (Å) | 18.063 ± 0.016 |
| Tremolite c (Å) | 5.260 ± 0.013 |
| Tremolite β (°) | 104.45 ± 0.08 |
| Clinochlore weight fraction (wt%) | 1.91 ± 0.10 |
| Clinochlore a (Å) | 5.318 ± 0.004 |
| Clinochlore b (Å) | 9.243 ± 0.006 |
| Clinochlore c (Å) | 14.650 ± 0.020 |
| Clinochlore β (°) | 95.09 ± 0.07 |
| Lizardite-2H1 weight fraction (wt%) | 0.90 ± 0.09 |
| Lizardite-2H1 a (Å) | 5.355 ± 0.008 |
| Lizardite-2H1 c (Å) | 14.898 ± 0.016 |
| Talc weight fraction (wt%) | 0.41 ± 0.10 |
| Phlogopite-2M1 weight fraction (wt%) | 0.16 ± 0.07 |

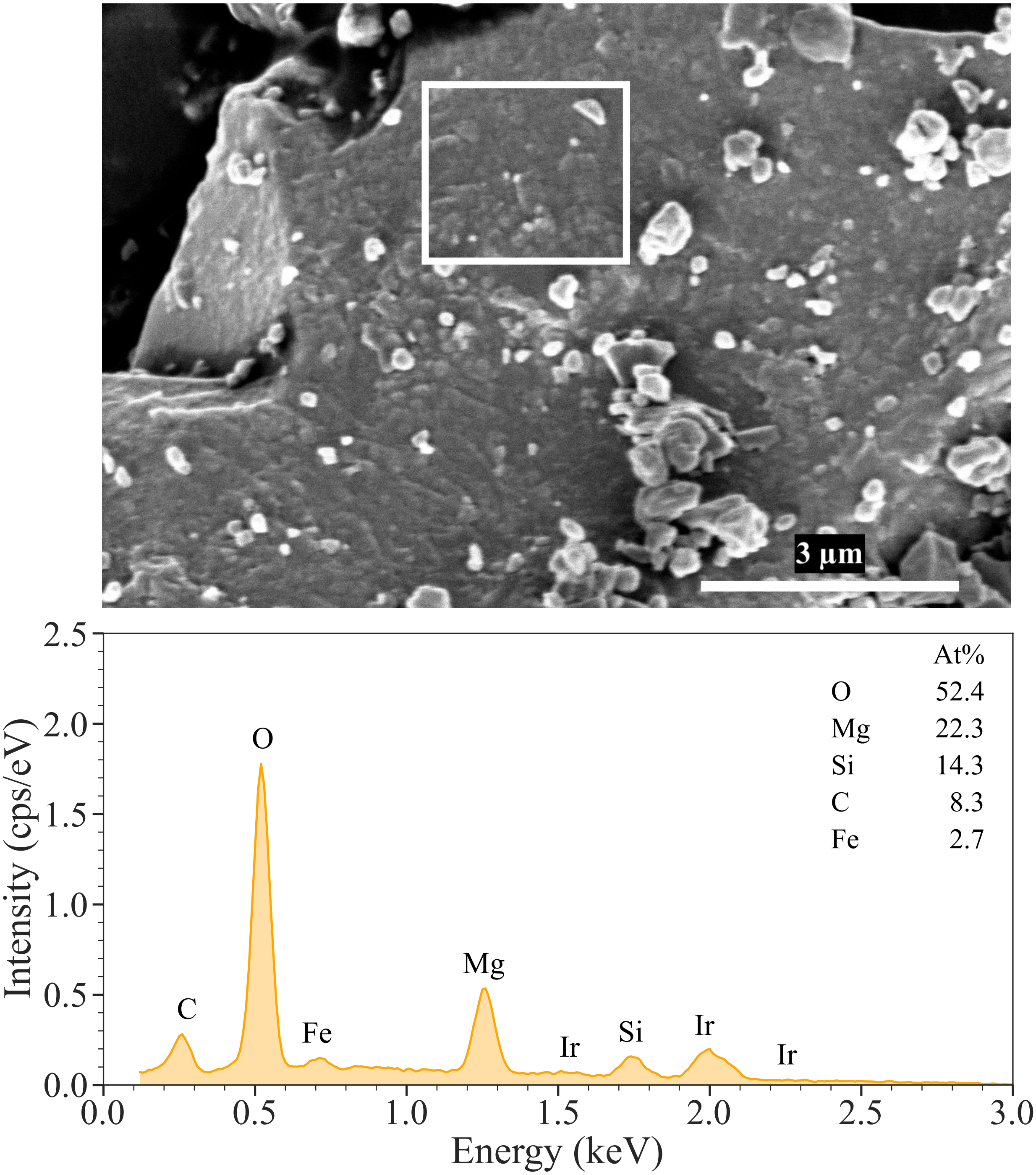

**Figure S2.** SEM image and EDS analysis (of the rectangular region shown in image) for the 32 hours milled sample at 3 kV, giving a Mg/Si ratio of 1.56.

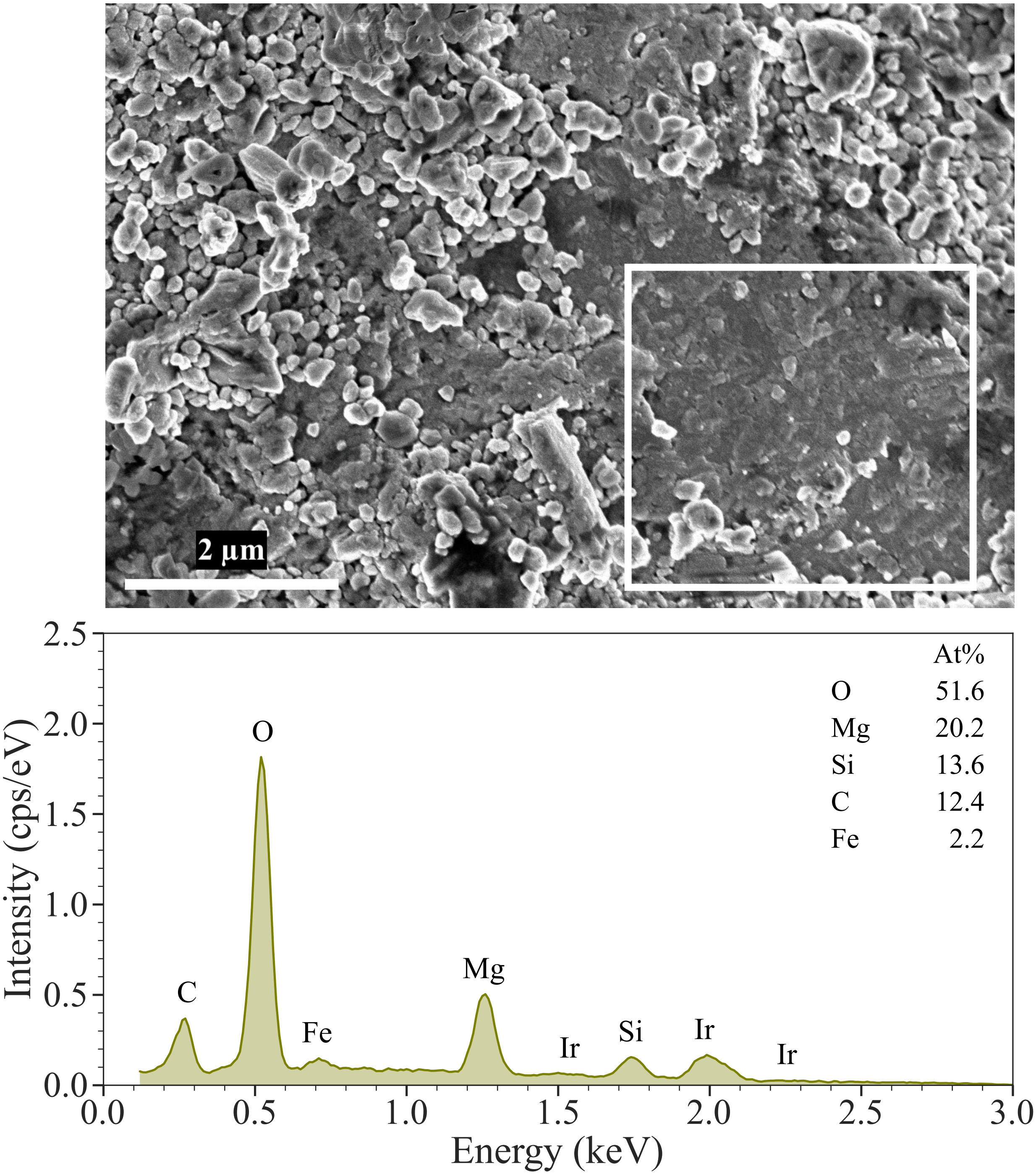

**Figure S3.** SEM image and EDS analysis (of the rectangular region shown in image) for the 32 hours heated dry sample at 3 kV, giving a Mg/Si ratio of 1.49.

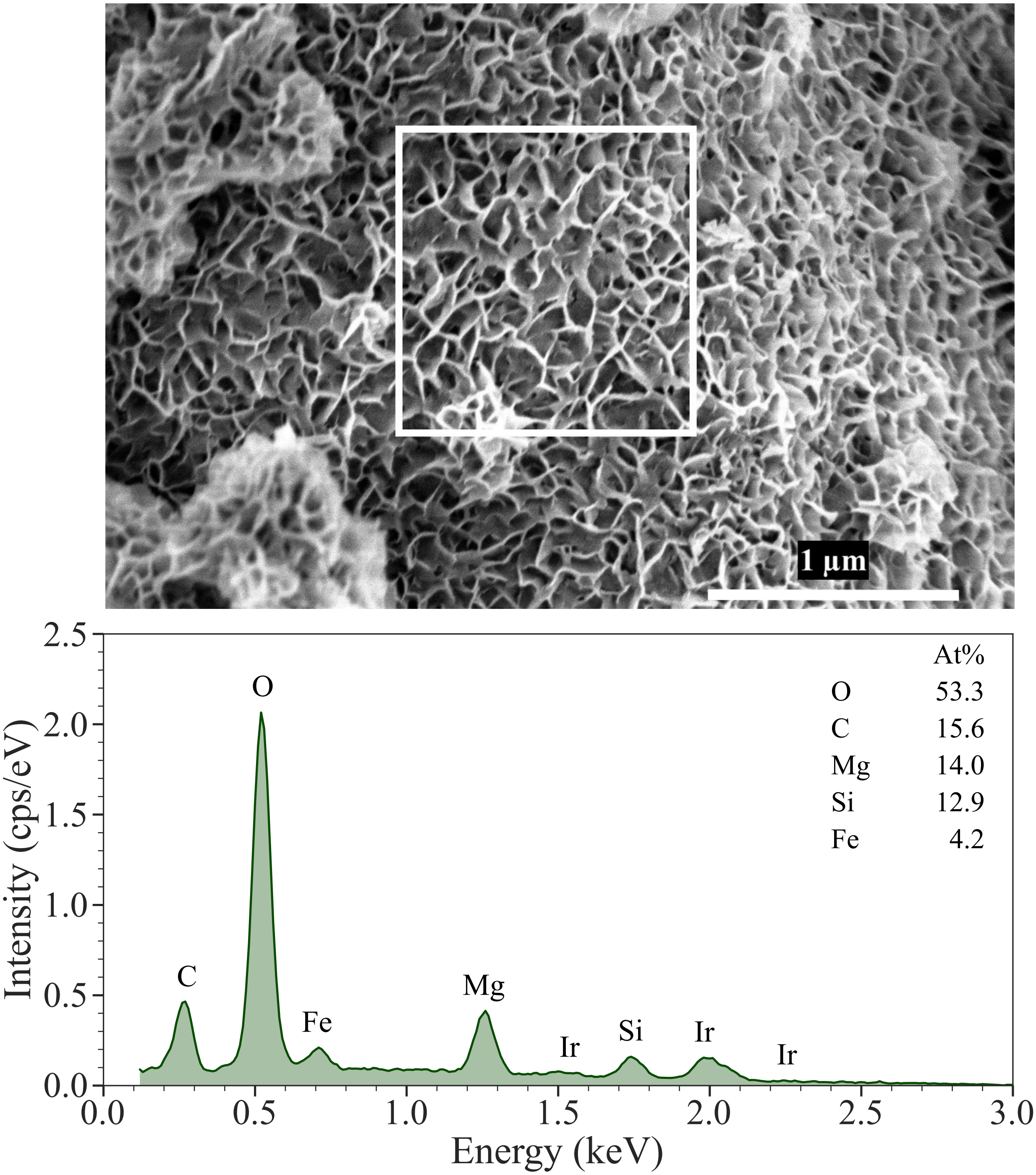

**Figure S4.** SEM image and EDS analysis (of the rectangular region shown in image) for the 32 hours heated wet sample at 3 kV, giving a Mg/Si ratio of 1.09.